\documentclass[a4paper,11pt]{article}

\usepackage[
    a4paper,
    left=2.5cm,
    right=2.5cm,
    top=2.5cm,
    bottom=2.5cm
]{geometry}

\usepackage{amsmath}
\usepackage{amssymb}

\usepackage{graphicx}
\graphicspath{{./figures/}}
\usepackage{booktabs}
\usepackage{siunitx}


\usepackage[T1]{fontenc}
\usepackage{lmodern}
\usepackage{microtype}

\usepackage{titlesec}
\titleformat{\section}
    {\raggedright\Large\bfseries}
    {\thesection}{1em}{}

\usepackage{authblk}
\usepackage[hidelinks]{hyperref}

\hypersetup{
    pdftitle={ArcPsi: A Parameter-Efficient Pfaffian Neural Wavefunction with Many-Body Backflow},
}

\title{
    ArcPsi: A Parameter-Efficient Pfaffian Neural Wavefunction with Many-Body Backflow
}
\author[1,2]{Yujie Xue}
\author[1]{Dong H. Zhang\thanks{Corresponding author: \texttt{zhangdh@dicp.ac.cn}}}

\affil[1]{State Key Laboratory of Chemical Reaction Dynamics,
Dalian Institute of Chemical Physics, Chinese Academy of Sciences,
Dalian 116023, China}

\affil[2]{School of Chemical Sciences,
University of Chinese Academy of Sciences,
Beijing 100049, China}

\date{}

\begin{document}

\maketitle

\begin{abstract}
We introduce ArcPsi, a neural wavefunction architecture based on Pfaffian pairing that combines explicit 
physical constraints with learnable many-body representations. Its ansatz incorporates a Jastrow factor 
for electron correlation, an STO-inspired radial parameterization of electron-pairing functions, and radial 
and angular Backflow features generated by message passing. Multicenter aggregation further incorporates 
the electronic environment into the pairing representation. For optimization, we employ a blockwise 
dual-space stochastic reconfiguration (Dual-SR) scheme with independent damping parameters for different 
parameter blocks.

We evaluate ArcPsi on second-period atoms and diatomic and polyatomic molecules. For systems with 
available high-accuracy reference energies, ArcPsi recovers 99.0\%--99.9\% of the correlation energy. 
Most ArcPsi models contain fewer than $3\times10^5$ trainable parameters, and the reported accuracy is 
reached within 300--5000 variational optimization steps. On shared molecular benchmarks, ArcPsi uses 
fewer parameters than representative FermiNet and Psiformer configurations. These results show that 
physical priors and structured many-body representations can yield accurate neural wavefunctions with 
relatively compact parameterizations.
\end{abstract}
\section{Introduction}

Accurate electronic-structure calculations are essential for understanding atomic and molecular properties,
chemical bonding, and reactions. A central challenge is to describe electron correlation while satisfying
the antisymmetry required by fermionic exchange. Electron correlation includes dynamic correlation, arising
from correlated electron motion, and static correlation, associated with near-degenerate electronic
configurations. Although conventional methods such as configuration interaction and coupled cluster theory
are highly successful, strongly correlated systems can require large configuration spaces or high-order
excitations. Variational Monte Carlo (VMC) provides an alternative by directly optimizing trial wavefunctions
through stochastic estimates of the energy, with accuracy depending on both the wavefunction ansatz and
the optimization procedure \cite{foulkes2001qmc,hermann2023review}.

Conventional quantum Monte Carlo wavefunctions often combine an antisymmetric Slater determinant with a
symmetric Jastrow factor. The Jastrow factor captures short-range electron correlation and can enforce the
Coulomb cusp conditions, but a positive symmetric factor does not change the nodal surface. Backflow
transformations address this limitation by introducing effective electron coordinates that depend on the
many-electron configuration. Pfaffian wavefunctions extend the antisymmetric representation beyond
a single determinant by constructing many-electron states from electron-pairing functions. Previous studies
have demonstrated the benefits of Pfaffian pairing and Backflow transformations in electronic-structure
quantum Monte Carlo \cite{bajdich2006pfaffian,bajdich2008pfaffian}.

Recent neural wavefunctions combine flexible neural representations with physically motivated structures.
PauliNet incorporates physical constraints and orbital-based prior knowledge \cite{hermann2020paulinet},
while FermiNet parameterizes orbitals that depend on the electronic environment, and Psiformer incorporates
self-attention into a related determinant ansatz \cite{pfau2020ferminet,vonglehn2023psiformer}. DeepQMC provides
a modular framework for developing neural wavefunctions \cite{schatzle2023deepqmc}. Beyond determinant
representations, Neural Pfaffians have explored learnable pairing functions and generalization across molecular
systems \cite{gao2024neuralpfaffians}, and message-passing Pfaffian-Jastrow wavefunctions have been developed
for ultracold Fermi gases \cite{kim2024fermigases}. In this work, we focus on the physical parameterization of
pairing functions for all-electron atomic and molecular calculations, aiming to achieve high variational
accuracy with a compact model.

Here, we introduce ArcPsi (Angular-Radial Coupling Psi), a neural wavefunction that combines explicit
physical structures with learnable many-body representations. Its main design principle is to separate
radial and angular information during feature construction and couple them when forming the pairing
functions. Inspired by electron-electron-nucleus Backflow and geometric message passing
\cite{lopezrios2006,gilmer2017mpnn,schutt2017schnet,gasteiger2020dimenet}, we develop two complementary
Backflow branches. The radial branch introduces Affine Bi-Track Attention (ABTA), which combines
distance-dependent affine modulation with separate magnitude and sign representations. Dynamic
Matrix-Valued Edges then transform electronic features through matrices that depend on the electronic
environment. The angular branch introduces Cross-Head Bilinear Attention (CHBA), which explicitly
couples features across attention heads to represent directional correlations.

A second contribution is the construction of the pairing functions themselves. Inspired by Slater-type
orbitals (STOs) \cite{slater1930atomic}, we combine radial functions with adaptive exponential gates
and separately learned angular functions through elementwise multiplication. For molecules, pairing
contributions within and across nuclear centers are aggregated before Pfaffian evaluation. ArcPsi
further distinguishes a Hartree--Fock pretrained channel from additional variational channels that
incorporate both same-spin and opposite-spin pairing. Together with the Jastrow factor, this construction
is intended to incorporate known physical properties explicitly while directing the neural representation
towards more complex electron correlations.

Finally, to accommodate the different numerical characteristics of these wavefunction channels, we
employ a blockwise dual-space stochastic reconfiguration (Dual-SR) scheme with independent damping
parameters. Building on sample-space formulations of stochastic reconfiguration \cite{chen2024minsr},
this strategy allows different parameter blocks to be preconditioned separately. We evaluate ArcPsi
on second-period atoms and small molecules, recovering approximately 99.0\%--99.9\% of the correlation
energy for systems with available high-accuracy reference energies. Most models contain fewer than
$2.9\times10^5$ trainable parameters, and ArcPsi uses fewer parameters than representative FermiNet and
Psiformer configurations on shared molecular benchmarks.

\section{Methods}

\subsection{Overall ArcPsi Wavefunction Ansatz}

\begin{figure}[htbp]
    \centering
    \includegraphics[
        width=1.0\linewidth,
    ]{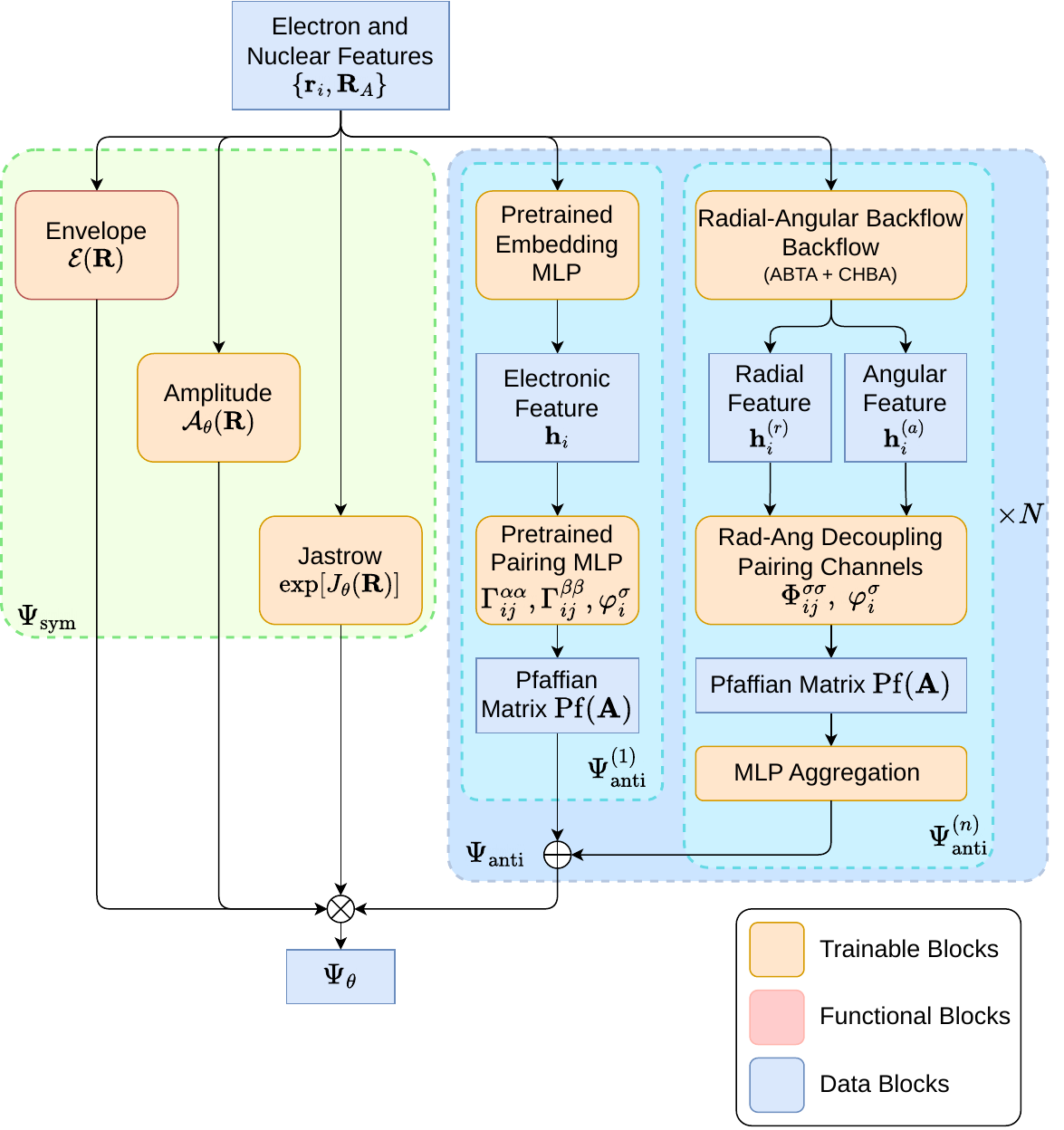}
    \caption{Overall architecture of ArcPsi.}
    \label{fig:main}
\end{figure}

ArcPsi combines a permutation-symmetric amplitude component with an antisymmetric Pfaffian component to satisfy 
fermionic exchange antisymmetry while describing electron pairing and many-body correlations. The overall ansatz is expressed as
\begin{equation}
    \Psi(\mathbf R) = \Psi_{\mathrm{sym}}(\mathbf R) \times \Psi_{\mathrm{anti}}(\mathbf R),
\end{equation}
where
\begin{align}
    \Psi_{\mathrm{sym}}(\mathbf R) &= 
    \exp[J(\mathbf R)] \times \mathcal E(\mathbf R) \times \mathcal A(\mathbf R),\\
    \Psi_{\mathrm{anti}}(\mathbf{R}) &= 
    \Psi_{\mathrm{anti}}^{(1)}(\mathbf{R}) + \Psi_{\mathrm{anti}}^{(2)}(\mathbf{R}) + \cdots,
\end{align}
Here, $\mathbf R=(\mathbf r_1,\ldots,\mathbf r_{N_e})$ denotes the electronic configuration, while the nuclear positions $\{\mathbf R_A\}_{A=1}^{N_a}$ are fixed under the Born--Oppenheimer approximation. The factors $J(\mathbf R)$, $\mathcal E(\mathbf R)$, and $\mathcal A(\mathbf R)$ are invariant under electron 
permutations and represent the Jastrow factor, spatial envelope, and amplitude modulation function, respectively. 
Each antisymmetric channel is constructed from a real antisymmetric pairing matrix, $\mathbf A=-\mathbf A^{\mathrm T}$. The overall architecture is summarized in Fig.~\ref{fig:main}.

In this ansatz, the antisymmetric component is constructed from many-body Backflow representations. For each electron, we define the center-resolved feature collection
\begin{equation}
    \mathcal B_i^{(n)}(\mathbf R)
    =
    \left\{
        \left(
        \mathbf h_{iA}^{(r,n)},
        \mathbf h_{iA}^{(a,n)}
        \right)
    \right\}_{A=1}^{N_a}.
\end{equation}
Each Pfaffian channel is parameterized using these environment-dependent radial and angular features. The message-passing operations are equivariant with respect to electron permutations: exchanging electrons permutes the corresponding electron-indexed features while leaving the nuclear-center index unchanged. Together with the antisymmetric construction of the pair functions, this ensures that each Pfaffian channel, and hence their linear combination, has the required fermionic exchange antisymmetry.

The Pfaffian component encodes fermionic antisymmetry and pairing correlations, while many-body Backflow incorporates 
environmental effects and enhances the flexibility of the nodal structure. The symmetric components describe explicit 
correlations and spatial modulation. Their detailed constructions and the multicenter extension are presented in 
the following sections.


\subsection{Many-Body Message-Passing Backflow}

Electron interactions make the effective distribution of each electron dependent on the configuration of the other electrons. To incorporate these many-body correlations into ArcPsi, we introduce a message-passing (MP) Backflow parameterization. Here, Backflow refers to a feature-level transformation: the network updates electron-indexed radial and angular representations rather than explicitly displacing the electron coordinates. The Backflow module is divided into two branches, radial and 
angular, which separately encode distance and directional information. The resulting features are combined in the subsequent construction of the pairing functions.

\paragraph{Radial Message Passing with Affine Bi-Track Attention.}

Traditional Backflow methods introduce quasiparticle coordinates that depend on the many-electron configuration, 
thereby improving the description of electronic correlations and nodal structures. For inhomogeneous systems, 
López Ríos et al. further introduced electron-electron-nucleus Backflow terms \cite{lopezrios2006}, whose 
coefficients depend on $r_{iA}$, $r_{jA}$, and $r_{ij}$, incorporating the local geometry of three interacting 
particles into the coordinate transformation.

Inspired by this construction, we introduce a message-passing mechanism based on the geometric relationships 
between electrons. Specifically, electron-nucleus distances are used to construct node features, while 
electron-electron distances are incorporated into the attention scores through spatial biases and gating 
operations.

We represent the many-electron system as a fully connected graph, where each electron corresponds to a node 
and every pair of electrons is connected by an edge. This allows each electron to directly receive information 
from all other electrons through a single aggregation step. For molecular systems with multiple nuclei, message passing is performed around each nuclear center, and the resulting features are combined using a Transformer 
architecture.

Based on these considerations, we employ Affine Bi-Track Attention (ABTA) to construct the edge features, followed 
by Dynamic Matrix-Valued Edges to parameterize electron interactions and update the radial features.

Consider a system containing $N_e$ electrons and $N_a$ nuclei. Let $\mathbf r_i$ and $\mathbf R_A$ denote the 
positions of electron $i$ and nucleus $A$, respectively. The electron-nucleus and electron-electron distances 
are defined as
\begin{equation}
    r_{iA}=|\mathbf r_i-\mathbf R_A|,  \qquad
    r_{ij}=|\mathbf r_i-\mathbf r_j|.
\end{equation}

The initial radial features are obtained using an embedding network implemented as a multilayer perceptron (MLP):
\begin{equation}
    \mathbf h_{iA}^{(r,n,0)}
    = f_{\mathrm{embed}}^{(r,n)}(r_{iA}),
\end{equation}
where $\mathbf h_{iA}^{(r,n,0)}\in\mathbb R^D$, $D$ is the feature dimension, and $n$ denotes the wavefunction 
branch. For simplicity, we omit the branch index $n$ in the following and write $\mathbf h_{iA}^{(r,0)}$.

To construct the edge features, we use ABTA to incorporate the geometric information $(r_{iA},r_{jA},r_{ij})$. 
Since electron interactions can contribute with either positive or negative signs, conventional attention weights 
based on Softmax are insufficient to represent signed interactions. We therefore introduce two parallel branches: 
one describes the magnitude of the attention scores, while the other encodes their signs.

For each nuclear center, the input features $\mathbf h_{iA}^{(r,\ell)}\in\mathbb R^D$ are projected into Query 
and Key representations and divided into $H$ heads:
\begin{align}
    \mathbf Q_{iA}
    &= \operatorname{reshape}(W_{Q,A}\mathbf h_{iA}^{(r,\ell)}
    + \mathbf b_{Q,A}), \\
    \mathbf K_{iA}
    &= \operatorname{reshape}(W_{K,A}\mathbf h_{iA}^{(r,\ell)}
    + \mathbf b_{K,A}), \\
    \mathbf Q_{iA}^{(\mathrm{sign})}
    &= \operatorname{reshape}(W_{Q,A}^{(\mathrm{sign})}
    \mathbf h_{iA}^{(r,\ell)}
    + \mathbf b_{Q,A}^{(\mathrm{sign})}),\\
    \mathbf K_{iA}^{(\mathrm{sign})}
    &= \operatorname{reshape}(W_{K,A}^{(\mathrm{sign})}
    \mathbf h_{iA}^{(r,\ell)}
    + \mathbf b_{K,A}^{(\mathrm{sign})}),
\end{align}
where
$\mathbf Q_{iA},\mathbf K_{iA},
\mathbf Q_{iA}^{(\mathrm{sign})},\mathbf K_{iA}^{(\mathrm{sign})}
\in\mathbb R^{H\times d_h}$,
$H$ is the number of heads, and $d_h=D/H$ is the feature dimension per head.

For each electron pair $(i,j)$, the distance $r_{ij}$ is mapped to a spatial feature through a self-gated embedding:
\begin{equation}
    \mathbf b_{ijA}^{(\mathrm{dist})}
    = f_{\mathrm{embed},A}^{\mathrm{(dist)}}(r_{ij})^2
    \cdot r_{ij},
\end{equation}
where $\mathbf b_{ijA}^{(\mathrm{dist})}\in\mathbb R^H$. The matching scores for each head $a$ are then calculated as
\begin{equation}
    s_{ijA,a}
    = \frac{\mathbf Q_{iA,a}^{T}\mathbf K_{jA,a}}{\sqrt{d_h}},
    \qquad
    s_{ijA,a}^{(\mathrm{sign})}
    = \frac{
    {\mathbf Q_{iA,a}^{(\mathrm{sign})}}^T
    \mathbf K_{jA,a}^{(\mathrm{sign})}
    }{\sqrt{d_h}}.
\end{equation}

The spatial features are further mapped to multiplicative modulation coefficients and additive biases using shared MLPs:
\begin{align}
    (g_{ijA,a},b_{ijA,a})
    &=\operatorname{MLP}_{\mathrm{spa},A}
    (\mathbf b_{ijA}^{(\mathrm{dist})}), \\
    (g_{ijA,a}^{(\mathrm{sign})},b_{ijA,a}^{(\mathrm{sign})})
    &=\operatorname{MLP}_{\mathrm{sign},A}
    (\mathbf b_{ijA}^{(\mathrm{dist})}).
\end{align}

The attention scores are subsequently modulated as
\begin{align}
    \tilde{s}_{ijA,a}
    &=
    [1+\lambda_{\mathrm{mul},A}\tanh(g_{ijA,a})]s_{ijA,a}
    +\lambda_{\mathrm{add},A}b_{ijA,a},\\
    \tilde{s}_{ijA,a}^{(\mathrm{sign})}
    &=
    [1+\lambda_{\mathrm{mul},A}^{(\mathrm{sign})}
    \tanh(g_{ijA,a}^{(\mathrm{sign})})]
    s_{ijA,a}^{(\mathrm{sign})}
    +\lambda_{\mathrm{add},A}^{(\mathrm{sign})}
    b_{ijA,a}^{(\mathrm{sign})}.
\end{align}
Here, $\lambda_{\mathrm{mul}}$ and $\lambda_{\mathrm{add}}$ control the multiplicative and additive contributions, respectively, allowing the spatial geometry to modulate both the magnitude and preference of the attention scores.

The magnitude scores are normalized using Softmax over the sending electron index, while the sign scores are passed through a hyperbolic tangent function. The two branches are then combined elementwise:
\begin{equation}
    A_{ijA,a}
    =
    \frac{\exp(\tilde{s}_{ijA,a})}
    {\sum_{k=1}^{N_e}\exp(\tilde{s}_{ikA,a})}
    \odot \operatorname{Tanh}(\tilde{s}_{ijA,a}^{\mathrm{(sign)}}),
\end{equation}
where $\odot$ denotes elementwise multiplication. The resulting attention tensor has dimensions
$N_e\times N_e\times N_a\times H$.

The attention weights are then used as edge features to construct Dynamic Matrix-Valued Edges. Specifically, they are mapped to dynamic transformation matrices:
\begin{equation}
    \mathbf T_{ijA}^{(r,\ell)}
    =
    \operatorname{reshape}_{D\times D}
    \left[\mathcal F_T^{(r)}(A)\right],
\end{equation}
for atomic systems, and
\begin{equation}
    \left(
    \mathbf T_{ijA,g}^{(r,\ell)},
    \mathbf T_{ijA,b}^{(r,\ell)}
    \right)
    =
    \operatorname{reshape}_{2\times D\times D}
    \left[\mathcal F_T^{(r)}(A)\right],
\end{equation}
for molecular systems.

Here, $\mathbf T_{ijA}^{(r,\ell)}\in\mathbb R^{D\times D}$ denotes a dynamic transformation matrix, and $\mathcal F_T^{(r)}$ is a learnable edge mapping function. For atomic systems, it is implemented as an MLP for feature mixing and dimension alignment. For molecular systems, a Transformer first mixes features across the nuclear dimension $N_a$, followed by an MLP that generates separate matrices for multiplicative modulation and additive bias.

The messages for atomic systems are obtained by applying the dynamic matrices to the sender features and summing over all electrons:
\begin{equation}
    \mathbf m_{iA}^{(r,\ell)}
    =
    \sum_{j=1}^{N_e}
    \mathbf T_{ijA}^{(r,\ell)}
    \mathbf h_{jA}^{(r,\ell)}.
\end{equation}

For molecular systems, two message branches are constructed:
\begin{align}
    \mathbf m_{iA,g}^{(r,\ell)}
    &=
    \sum_{j=1}^{N_e}
    \mathbf T_{ijA,g}^{(r,\ell)}
    \mathbf h_{jA}^{(r,\ell)},\\
    \mathbf m_{iA,b}^{(r,\ell)}
    &=
    \sum_{j=1}^{N_e}
    \mathbf T_{ijA,b}^{(r,\ell)}
    \mathbf h_{jA}^{(r,\ell)}.
\end{align}
The summation includes the self-interaction term $j=i$. Thus, each electron receives information from all other electrons, with the interactions determined by the corresponding geometric environment and node features.

For atomic systems, the radial features are updated through an additive residual connection:
\begin{equation}
    \mathbf h_{iA}^{(r,\ell+1)}
    =
    \mathbf h_{iA}^{(r,\ell)}
    +\mathbf m_{iA}^{(r,\ell)}.
\end{equation}

For molecular systems, the two message branches are used for multiplicative and additive feature modulation:
\begin{align}
    \mathbf h_{i,\mathrm{lin},A}^{(r,\ell)}
    &=
    \left[
    \operatorname{Linear}_{N_a\rightarrow N_a}
    \left(\mathbf h_{i,:}^{(r,\ell)}\right)
    \right]_A, \\
    \mathbf h_{iA}^{(r,\ell+1)}
    &=
    \mathbf h_{iA}^{(r,\ell)}
    +w_r\left(
    [1+\mu_{\mathrm{mul},A}^{(r)}
    \tanh(\mathbf m_{iA,g}^{(r,\ell)})]
    \mathbf h_{\mathrm{lin},A}^{(r,\ell)}
    +\mu_{\mathrm{add},A}^{(r)}
    \mathbf m_{iA,b}^{(r,\ell)}
    \right).
\end{align}

Through these message-passing layers, the radial features incorporate the many-electron environment and are subsequently used in the radial parameterization of the pairing functions.

\paragraph{Angular Message Passing with Cross-Head Bilinear Attention.}

The angular branch describes directional correlations between electrons. In quantum mechanics, the angular components of electronic orbitals are commonly represented by spherical harmonics $Y_l^m(\hat{\mathbf r})$. Couplings between different angular momenta can be expressed using tensor products and Clebsch--Gordan (CG) coefficients:
\begin{equation}
    \left[
    Y_{l_1}(\hat{\mathbf r}_i)
    \otimes
    Y_{l_2}(\hat{\mathbf r}_j)
    \right]_{LM}
    =
    \sum_{m_1,m_2}
    C_{l_1m_1,l_2m_2}^{LM}
    Y_{l_1}^{m_1}(\hat{\mathbf r}_i)
    Y_{l_2}^{m_2}(\hat{\mathbf r}_j),
\end{equation}
where $C_{l_1m_1,l_2m_2}^{LM}$ denotes the CG coefficient. This motivates the use of outer product based 
feature interactions to represent complex angular correlations between electrons.

For molecular systems, angular interactions are constructed around each nuclear center, and the resulting 
features are combined across different centers using a Transformer.

Based on this idea, we introduce Cross-Head Bilinear Attention (CHBA) to construct the angular message-passing 
operator. Unlike standard multi-head attention, which calculates Query-Key similarities within the same head, 
CHBA explicitly introduces bilinear interactions between different heads.

The initial angular features are obtained by applying an embedding network to the electron coordinates:
\begin{equation}
    \mathbf h_{iA}^{(a,n,0)}
    =
    f_{\mathrm{embed}}^{(a,n)}(\mathbf r_{iA}).
\end{equation}
As in the radial branch, we omit the branch index $n$ for simplicity and write $\mathbf h_{iA}^{(a,0)}$.

For the input features $\mathbf h_{iA}^{(a,\ell)}\in\mathbb R^D$, Query, Key, and Value projections are applied and divided into $H$ heads:
\begin{align}
    \mathbf Q_{iA}
    &=\operatorname{reshape}
    (W_{Q,A}\mathbf h_{iA}^{(a,\ell)}+\mathbf b_{Q,A}),\\
    \mathbf K_{iA}
    &=\operatorname{reshape}
    (W_{K,A}\mathbf h_{iA}^{(a,\ell)}+\mathbf b_{K,A}),\\
    \mathbf V_{iA}
    &=\operatorname{reshape}
    (W_{V,A}\mathbf h_{iA}^{(a,\ell)}+\mathbf b_{V,A}),
\end{align}
where
$\mathbf Q_{iA},\mathbf K_{iA},\mathbf V_{iA}
\in\mathbb R^{H\times d_h}$,
$H$ is the number of heads, and $d_h=D/H$.

For an electron pair $(i,j)$, CHBA constructs a bilinear correlation matrix across different heads:
\begin{equation}
    \mathbf S_{ijA}
    =
    \frac{1}{\sqrt{d_h}}
    \sum_{a=1}^{d_h}
    \mathbf q_{iA,:,a}\otimes\mathbf k_{jA,:,a}
    =
    \frac{\mathbf Q_{iA}\mathbf K_{jA}^T}{\sqrt{d_h}},
\label{eq:chba_outer_product}
\end{equation}
where $\mathbf q_{iA,:,a},\mathbf k_{jA,:,a}\in\mathbb R^H$ denote the Query and Key components across all heads at feature dimension $a$, respectively, and $\otimes$ denotes the outer product. Thus, $\mathbf S_{ijA}\in\mathbb R^{H\times H}$, with elements given by
\begin{equation}
    s_{ijA}^{uv}
    =
    \frac{(\mathbf q_{iA}^{u})^T\mathbf k_{jA}^{v}}{\sqrt{d_h}}
    =
    \frac{1}{\sqrt{d_h}}
    \sum_{a=1}^{d_h}q_{iA,u,a}k_{jA,v,a},
\label{eq:chba_score}
\end{equation}
where $u,v=1,\ldots,H$ denote the output and input heads, respectively. These two expressions describe the same bilinear interaction from the outer product and elementwise perspectives.

Although inspired by angular momentum coupling, CHBA does not explicitly use CG coefficients or assign predefined angular momentum quantum numbers to individual heads. It therefore does not enforce strict SO(3) equivariance; instead, it provides a learnable parameterization of directional feature interactions through bilinear projections.

To incorporate the relative importance of different electrons, Softmax normalization is applied over the sending electron index $j$ for each Query electron $i$ and head pair $(u,v)$:
\begin{equation}
    \alpha_{ijA}^{uv}
    =
    \frac{\exp(s_{ijA}^{uv})}
    {\sum_{k=1}^{N_e}\exp(s_{ikA}^{uv})}.
\end{equation}

The original bilinear scores are then modulated using a residual attention gate:
\begin{equation}
    \widetilde s_{ijA}^{uv}
    =
    s_{ijA}^{uv}
    \left[
    1+\omega(N_e\alpha_{ijA}^{uv}-1)
    \right],
\label{eq:chba_gate}
\end{equation}
where $\omega$ is a learnable scalar parameter. When all electrons receive equal attention weights, the modulated 
scores reduce to the original bilinear scores. This gate modulates the interaction strength according to the relative 
attention weights while retaining the signed bilinear scores as its input.

The modulated cross-head scores are applied to the Value features, followed by message aggregation over all electrons:
\begin{equation}
    \mathbf m_{iA}^{(a,\ell)}
    =
    W_{O,A}\operatorname{vec}
    \left(
    \left\{
    \sum_{j=1}^{N_e}\sum_{v=1}^{H}
    \widetilde s_{ijA}^{uv}\mathbf v_{jA}^{v}
    \right\}_{u=1}^{H}
    \right)
    +\mathbf b_{O,A}.
\label{eq:chba_message}
\end{equation}
Here, $\mathbf v_{jA}^{v}\in\mathbb R^{d_h}$ denotes the Value vector of the $v$-th head for electron $j$, and 
$\operatorname{vec}$ concatenates the features from different output heads. This operation enables each output 
head to aggregate information from different electrons and input heads.

For atomic systems, the aggregated messages are further transformed using an MLP $\mathcal F_T^{(a)}$ and added 
to the input features:
\begin{equation}
    \mathbf h_{iA}^{(a,\ell+1)}
    =
    \mathbf h_{iA}^{(a,\ell)}
    +
    \mathcal F_T^{(a)}
    \left(\mathbf m_{iA}^{(a,\ell)}\right).
\end{equation}

For molecular systems, the aggregated messages are processed by a mapping $\mathcal F_T^{(a)}$ consisting of a Transformer followed by an MLP. 
The Transformer mixes information across nuclear centers, while the MLP generates two branches for multiplicative modulation and additive bias:
\begin{equation}
    \left(
    \mathbf m_{iA,g}^{(a,\ell)},
    \mathbf m_{iA,b}^{(a,\ell)}
    \right)
    =
    \mathcal F_T^{(a)}
    \left(\mathbf m_{iA}^{(a,\ell)}\right).
\end{equation}
The angular features are then updated as
\begin{align}
    \mathbf h_{i,\mathrm{lin},A}^{(a,\ell)}
    &=
    \left[
    \operatorname{Linear}_{N_a\rightarrow N_a}
    \left(\mathbf h_{i,:}^{(a,\ell)}\right)
    \right]_A, \\
    \mathbf h_{iA}^{(a,\ell+1)}
    &=
    \mathbf h_{iA}^{(a,\ell)}
    +w_a\left(
    [1+\mu_{\mathrm{mul},A}^{(a)}
    \tanh(\mathbf m_{iA,g}^{(a,\ell)})]
    \mathbf h_{\mathrm{lin},A}^{(a,\ell)}
    +\mu_{\mathrm{add},A}^{(a)}
    \mathbf m_{iA,b}^{(a,\ell)}
    \right).
\end{align}

\begin{figure}[htbp]
    \centering
    \includegraphics[
        width=1.0\linewidth,
    ]{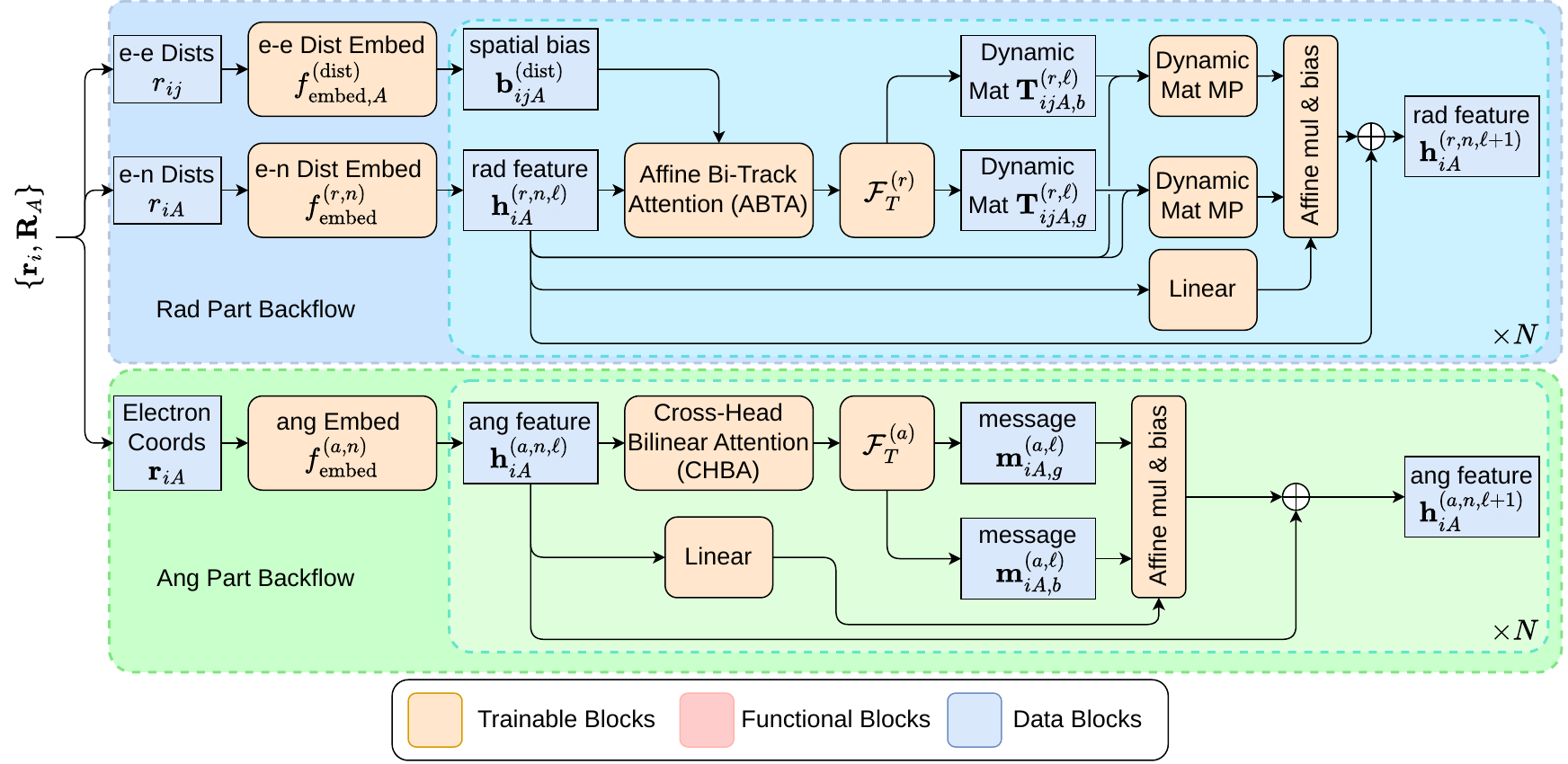}
    \caption{Radial and angular message-passing Backflow modules in ArcPsi. }
    \label{fig:backflow}
\end{figure}

The radial and angular branches are summarized in Fig.~\ref{fig:backflow}.

Through bilinear interactions and cross-electron aggregation, CHBA provides a flexible representation of complex 
angular dependencies. 

The resulting angular features $\mathbf h_{iA}^{(a,\ell+1)}$ are combined with the radial features in the 
subsequent Pfaffian parameterization.

\paragraph{Combination of Radial and Angular Features.}

After message passing, each electron is represented by separate radial and angular features at each nuclear center. For the $n$-th wavefunction branch, the center-resolved Backflow representation is
\begin{equation}
    \mathcal B_i^{(n)}(\mathbf R)
    =
    \left\{
    \left(
    \mathbf h_{iA}^{(r,n)},
    \mathbf h_{iA}^{(a,n)}
    \right)
    \right\}_{A=1}^{N_a},
\end{equation}
where $\mathbf R=(\mathbf r_1,\ldots,\mathbf r_{N_e})$ denotes the complete electronic configuration. For atomic systems, the nuclear-center index is omitted.

The radial and angular features are separately mapped in the subsequent pairing functions, followed by 
elementwise multiplication and a shared decoder to generate the pairing matrix elements. In this way, both 
types of information contribute to the final Pfaffian wavefunction.


\subsection{Pfaffian Pairing and Fermionic Antisymmetry}

The antisymmetric component of an electronic wavefunction is commonly represented by Slater determinants. While a
single determinant provides an efficient description of a dominant electronic configuration, more flexible antisymmetric
representations are desirable for systems with pronounced multiconfigurational character. We therefore employ neural
Pfaffian wavefunctions, which use electron-pair functions (geminals) as the building blocks of fermionic antisymmetry
\cite{bajdich2006pfaffian,bajdich2008pfaffian}. For an even number of electrons, $N_e=2m$, the Pfaffian of an antisymmetric matrix
$\mathbf A\in\mathbb R^{N_e\times N_e}$ is defined as
\begin{equation}
    \operatorname{Pf}(\mathbf A) = \frac{1}{2^m m!}\sum_{\pi\in S_{2m}}\operatorname{sgn}(\pi)
    \prod_{q=1}^{m}A_{\pi(2q-1),\pi(2q)}.
\label{eq:pf_definition}
\end{equation}
For four electrons, $\operatorname{Pf}(\mathbf A)=A_{12}A_{34}-A_{13}A_{24}+A_{14}A_{23}$, illustrating how different 
pairings are combined with the signs required by fermionic exchange. With electrons ordered by spin, the pairing 
matrix has the block form
\begin{equation}
    \mathbf A=
    \begin{pmatrix}
        \boldsymbol{\Gamma}^{\alpha\alpha} & \boldsymbol{\Phi}^{\alpha\beta}\\
        -(\boldsymbol{\Phi}^{\alpha\beta})^T & \boldsymbol{\Gamma}^{\beta\beta}
    \end{pmatrix},
\label{eq:pfaffian_matrix}
\end{equation}
where the diagonal blocks describe same-spin pairing and the off-diagonal block describes opposite-spin pairing. 
For odd $N_e$, an unpaired-orbital vector $\boldsymbol{\varphi}$ augments the matrix as
\begin{equation}
    \widetilde{\mathbf A} = \begin{pmatrix} 
        \mathbf A & \boldsymbol{\varphi}\\
        -\boldsymbol{\varphi}^{T} & 0
\end{pmatrix}
\end{equation}
Because $\operatorname{Pf}(\mathbf P\mathbf A\mathbf P^T)
=\det(\mathbf P)\operatorname{Pf}(\mathbf A)$ for a permutation matrix $\mathbf P$, the resulting ArcPsi wavefunction 
is antisymmetric provided that the pairing features transform equivariantly under electron permutations.

Our ansatz comprises multiple wavefunction channels, indexed by $n$, with $n=1$ denoting the Hartree--Fock pretrained 
channel. Each additional channel ($n\geq2$) has its own Backflow representation $\mathcal B^{(n)}$ and contains 
$K_n$ Pfaffian subchannels indexed by $k$. The final combination of wavefunction channels is defined in Sec.~2.1. 
In molecules, electron features retain an atomic center index $A$; pairing features are constructed from same-center 
($A=B$) and cross-center ($A\neq B$) contributions. The single-center atomic model is recovered when only one center 
is present.

\paragraph{Pretrained channel.}
Let $\mathbf h_{iA}^{p}\in\mathbb R^D$ be the embedding of electron $i$ relative to nucleus $A$; the center index 
is omitted for atoms. The same-center pair feature is explicitly antisymmetrized,
\begin{equation}
    \mathbf g_{ij,AA}^{\sigma,(1)} = f_{\theta,AA}^{(1)}\left([\mathbf h_{iA}^{p};\mathbf h_{jA}^{p}]\right)
    - f_{\theta,AA}^{(1)}\left([\mathbf h_{jA}^{p};\mathbf h_{iA}^{p}]\right),
\label{eq:pretrain_same_atom}
\end{equation}
where $[\cdot;\cdot]$ denotes feature concatenation and $f_{\theta,AA}^{(1)}$ is an MLP. To include intercenter pairing, 
we first construct single-electron features resolved by spin and nuclear center:
\begin{equation}
    \boldsymbol{\varphi}_{iA}^{\sigma,(1)} = f_{\varphi,\sigma,A}^{(1)}(\mathbf h_{iA}^{p}),
    \qquad \sigma\in\{\alpha,\beta\},
\end{equation}
For $A\neq B$, the cross-center feature is
\begin{equation}
    \mathbf g_{ij,AB}^{\sigma,(1)}
    =
    f_{\theta,AB}^{(1)}
    \left([\boldsymbol{\varphi}_{iA}^{\sigma,(1)};
          \boldsymbol{\varphi}_{jB}^{\sigma,(1)}]\right)
    -
    f_{\theta,AB}^{(1)}
    \left([\boldsymbol{\varphi}_{jA}^{\sigma,(1)};
          \boldsymbol{\varphi}_{iB}^{\sigma,(1)}]\right).
\label{eq:pretrain_cross_atom}
\end{equation}
The same-center and cross-center features are then aggregated by linear combination:
\begin{equation}
    \mathbf g_{ij}^{\sigma,(1)} = \sum_{A,B} w_{AB}^{(1)} \cdot \mathbf g_{ij,AB}^{\sigma,(1)}.
\end{equation}
For a spin sector with an odd electron count, the atom-centered single-electron features are aggregated in the same way:
\begin{equation}
    \boldsymbol{\varphi}_{i}^{\sigma,(1)} = \sum_{A} w_{A}^{(1)} \cdot \boldsymbol{\varphi}_{iA}^{\sigma,(1)}.
\end{equation}
Since the weights do not depend on the electron indices, the aggregated feature remains antisymmetric.
Unlike the variational channels below, the pretrained channel retains vector-valued pair features:
$\boldsymbol{\Gamma}_{ij}^{\sigma\sigma,(1)}
=\mathbf g_{ij}^{\sigma,(1)}\in\mathbb R^{D_p}$.
Pfaffians are evaluated independently for each feature component $d=1,\ldots,D_p$,
\begin{equation}
    \mathcal P_{\sigma,d}^{(1)}
    =\begin{cases}
    \operatorname{Pf}\!\left(
      \boldsymbol{\Gamma}_{:,:,d}^{\sigma\sigma,(1)}\right),
        &N_\sigma\ \text{even},\\[3pt]
    \operatorname{Pf}\!\begin{pmatrix}
      \boldsymbol{\Gamma}_{:,:,d}^{\sigma\sigma,(1)}
        &\boldsymbol{\varphi}_{:,d}^{\sigma,(1)}\\
      -(\boldsymbol{\varphi}_{:,d}^{\sigma,(1)})^T&0
    \end{pmatrix},
        &N_\sigma\ \text{odd}.
    \end{cases}
    \label{eq:pretrain_Pf}
\end{equation}
Here $\boldsymbol{\varphi}_{:,d}^{\sigma,(1)}$ denotes the corresponding unpaired-orbital component. Writing
$\boldsymbol{\mathcal P}_{\sigma}^{(1)} = (\mathcal P_{\sigma,1}^{(1)},\ldots, \mathcal P_{\sigma,D_p}^{(1)})^T$,
the pretrained antisymmetric channel becomes
\begin{equation}
    \Psi_{\mathrm{anti}}^{(1)}
    =D^{(1)}\left(\boldsymbol{\mathcal P}_\alpha^{(1)} \odot \boldsymbol{\mathcal P}_\beta^{(1)}\right).
\label{eq:pretrain_alpha_beta_cross}
\end{equation}
where $D^{(1)}$ is a bias-free linear decoder. This construction uses same-spin Pfaffians in the pretrained channel, 
with cross-center information incorporated into their vector-valued entries.

\paragraph{Variational channels.}
For $n\geq2$, the corresponding Backflow network generates radial and angular electron representations, 
$\mathbf h_{iA}^{(r,n)}$ and $\mathbf h_{iA}^{(a,n)}$, respectively. For Pfaffian subchannel $k$ and pairing type
$c\in\{\alpha\alpha,\beta\beta,\alpha\beta\}$, a same-center pair is represented by
\begin{align}
    \mathbf r_{ij,AA}^{c,(n,k)}
      &=R_{\theta_{c,A}^{(n,k)}}
        (\mathbf h_{iA}^{(r,n)},\mathbf h_{jA}^{(r,n)}),\nonumber\\
    \mathbf y_{ij,AA}^{c,(n,k)}
      &=Y_{\theta_{c,A}^{(n,k)}}
        (\mathbf h_{iA}^{(a,n)},\mathbf h_{jA}^{(a,n)}),\nonumber\\
    \mathbf f_{ij,AA}^{c,(n,k)}
      &=\mathbf r_{ij,AA}^{c,(n,k)}
        \odot\mathbf y_{ij,AA}^{c,(n,k)},\nonumber\\
    \mathbf g_{ij,AA}^{c,(n,k)}
      &=\mathbf f_{ij,AA}^{c,(n,k)}
        -\mathbf f_{ji,AA}^{c,(n,k)}.
    \label{eq:variational_same_atom}
\end{align}
The radial and angular functions $R$ and $Y$ are trainable; their construction is specified below. For cross-center pairs, 
we first form atom-centered single-electron features using the same radial-angular factorization,
\begin{equation}
    \boldsymbol{\varphi}_{iA}^{\sigma,(n,k)}
    =R_{\theta_{u,A}^{(n,k)}}(\mathbf h_{iA}^{(r,n)})
     \odot
     Y_{\theta_{u,A}^{(n,k)}}(\mathbf h_{iA}^{(a,n)}).
    \label{eq:single_orb}
\end{equation}
The cross-center pair feature is then
\begin{equation}
    \begin{aligned}
    \mathbf g_{ij,AB}^{c,(n,k)}
    =
    F_{AB}^{c,(n,k)}
    \left([\boldsymbol{\varphi}_{iA}^{\sigma_i,(n,k)}; \boldsymbol{\varphi}_{jB}^{\sigma_j,(n,k)}]\right)
    -
    F_{AB}^{c,(n,k)}
    \left([\boldsymbol{\varphi}_{jA}^{\sigma_j,(n,k)}; \boldsymbol{\varphi}_{iB}^{\sigma_i,(n,k)}]\right),
    \end{aligned}
\label{eq:cross_atom_pair_regular}
\end{equation}
where $A \neq B$ and $(\sigma_i,\sigma_j)$ is determined by $c$. Both terms use the same MLP $F_{AB}^{c,(n,k)}$. 
Parameter sharing is selected separately for each system. The same-spin $\alpha\alpha$ and $\beta\beta$ branches 
may use either shared or independent parameters. Likewise, networks associated with symmetry-equivalent nuclear 
centers may share parameters or be parameterized independently. We retain independent parameters when this 
keeps the model size manageable, and introduce sharing when separate parameter sets would substantially 
increase the parameter count.

The center-resolved pair features are linearly combined and decoded,
\begin{align}
    \mathbf g_{ij}^{c,(n,k)} &= \sum_{A,B} w_{AB}^{c,(n,k)} \cdot \mathbf g_{ij,AB}^{c,(n,k)}, \\
    g_{ij}^{c,(n,k)} &= D^{(n)}\left(\mathbf g_{ij}^{c,(n,k)}\right).
\end{align}
Within each wavefunction channel, the decoder $D^{(n)}$ is shared by the pair and unpaired branches. It is implemented 
as a bias-free MLP with odd activations ($\tanh$), so that $D^{(n)}(-\mathbf v)=-D^{(n)}(\mathbf v)$; hence decoding 
preserves the antisymmetry of the pair features. The resulting scalar entries define
\begin{align}
    \Gamma_{ij}^{\alpha\alpha,(n,k)} = g_{ij}^{\alpha\alpha,(n,k)},\qquad
    \Gamma_{ij}^{\beta\beta,(n,k)}   = g_{ij}^{\beta\beta,(n,k)}, \qquad
    \Phi_{ij}^{\alpha\beta,(n,k)}    = g_{ij}^{\alpha\beta,(n,k)}.
\end{align}
For odd electron systems, the unpaired orbital is similarly obtained by aggregating the atom-centered features,
\begin{equation}
    \varphi_i^{\sigma,(n,k)} = D^{(n)} \left( 
        \sum_A w_A^{\sigma,(n,k)} \cdot \boldsymbol{\varphi}_{iA}^{\sigma,(n,k)} 
    \right).
\label{eq:molecular_single_orbital}
\end{equation}
Each subchannel yields a scalar Pfaffian
$P_k^{(n)}=\operatorname{Pf}(\mathbf A^{(n,k)})$,
with $\mathbf A^{(n,k)}$ assembled as in Eq.~\eqref{eq:pfaffian_matrix} (and augmented by the unpaired orbital 
when required). The subchannel outputs are mixed only \emph{after} Pfaffian evaluation:
\begin{equation}
    \Psi_{\mathrm{anti}}^{(n)}
    =M_{\eta}^{(n)}\!\left(
       P_1^{(n)},\ldots,P_{K_n}^{(n)}
     \right).
    \label{eq:pfaffian_subchannel_mixing}
\end{equation}
Here $M_{\eta}^{(n)}$ is another bias-free, $\tanh$-activated MLP. Its oddness ensures that a simultaneous sign 
change of all Pfaffian outputs produces the required sign change of the channel wavefunction.

\paragraph{STO-inspired radial-angular factorization.}
The radial function in Eq.~\eqref{eq:variational_same_atom} employs an adaptive exponential gate. For a concatenated 
radial input $\mathbf z_{ij,AA}^{(r,n)} = [\mathbf h_{iA}^{(r,n)};\mathbf h_{jA}^{(r,n)}]$, we use
\begin{align}
    R_{\theta_{c,A}^{(n,k)}}\left(\mathbf h_{iA}^{(r,n)},\mathbf h_{jA}^{(r,n)}\right) &= \operatorname{MLP}_R
    \left(\exp\left[
        -\boldsymbol{\zeta}_{\theta_{c,A}^{(n,k)}}(\mathbf z_{ij,AA}^{(r,n)})\odot\mathbf z_{ij,AA}^{(r,n)}
    \right]\right), \\ 
    \boldsymbol{\zeta}_{\theta}(\mathbf z)
    &= \left[\operatorname{MLP}_{\zeta}(\mathbf z)\right]^{\odot2}.
\end{align}
The exponential and square act elementwise; the squared output constrains the gate coefficients to be nonnegative. 
The single radial function has similar form:
\begin{align}
    R_{\theta_{u,A}^{(n,k)}}(\mathbf{h}_{iA}^{(r,n)}) &= \operatorname{MLP}_{u,R} 
    \left(\exp\left[
        -\boldsymbol{\zeta}_{\theta_{u,A}^{(n,k)}}(\mathbf{h}_{iA}^{(r,n)}) \odot \mathbf{h}_{iA}^{(r,n)} 
    \right]\right), \\
    \boldsymbol{\zeta}_{\theta}(\mathbf h) &= \left[ \operatorname{MLP}_{u,\zeta}(\mathbf h) \right]^{\odot 2}.
\end{align}
The angular function has more simplified structure, for a concatenated angular input 
$\mathbf z_{ij,AA}^{(a,n)} = [\mathbf h_{iA}^{(a,n)};\mathbf h_{jA}^{(a,n)}]$, we use
\begin{align}
    Y_{\theta_{c,A}^{(n,k)}}\left(\mathbf h_{iA}^{(a,n)},\mathbf h_{jA}^{(a,n)}\right) &= \operatorname{MLP}_Y
    \left(\mathbf z_{ij,AA}^{(a,n)}\right), \\
    Y_{\theta_{u,A}^{(n,k)}}\left(\mathbf h_{iA}^{(a,n)}\right) &= \operatorname{MLP}_{u,Y}
    \left(\mathbf h_{iA}^{(a,n)}\right).
\end{align}

This factorization is motivated by Slater-type orbitals (STOs)~\cite{slater1930atomic},
\begin{equation}
    \chi_{nlm}(\mathbf r)
    =N_{nl}r^{n-1}e^{-\zeta r}Y_l^m(\hat{\mathbf r}),
    \label{eq:sto_reference}
\end{equation}
whose radial exponential and angular factors suggest a useful separation of spatial dependencies. In Cartesian coordinates, 
solid harmonics $r^lY_l^m(\hat{\mathbf r})$ are homogeneous harmonic polynomials. This motivates the broader polynomial--exponential 
family
\begin{equation}
    \phi_{ijk,\mu}(\mathbf r)
    =x^iy^jz^k e^{-\zeta_\mu r},
    \qquad i,j,k\in\mathbb N_0.
    \label{eq:polynomial_exponential_family}
\end{equation}
The monomials $x^iy^jz^k$ generate the polynomial ring
$\mathbb R[x,y,z]$, which is closed under addition and multiplication. On compact subsets of $\mathbb R^3$, real 
polynomials are dense in the continuous functions. This algebraic viewpoint motivates using a nonlinear angular 
network instead of explicitly enumerating polynomial basis functions, while the adaptive exponential gate supplies 
a learnable counterpart to the radial factor. In our implementation, however, the gate acts on \emph{learned radial embeddings}, 
not necessarily on the physical distance $r$. 

\begin{figure}[htbp]
    \centering
    \includegraphics[
        width=1.0\linewidth,
    ]{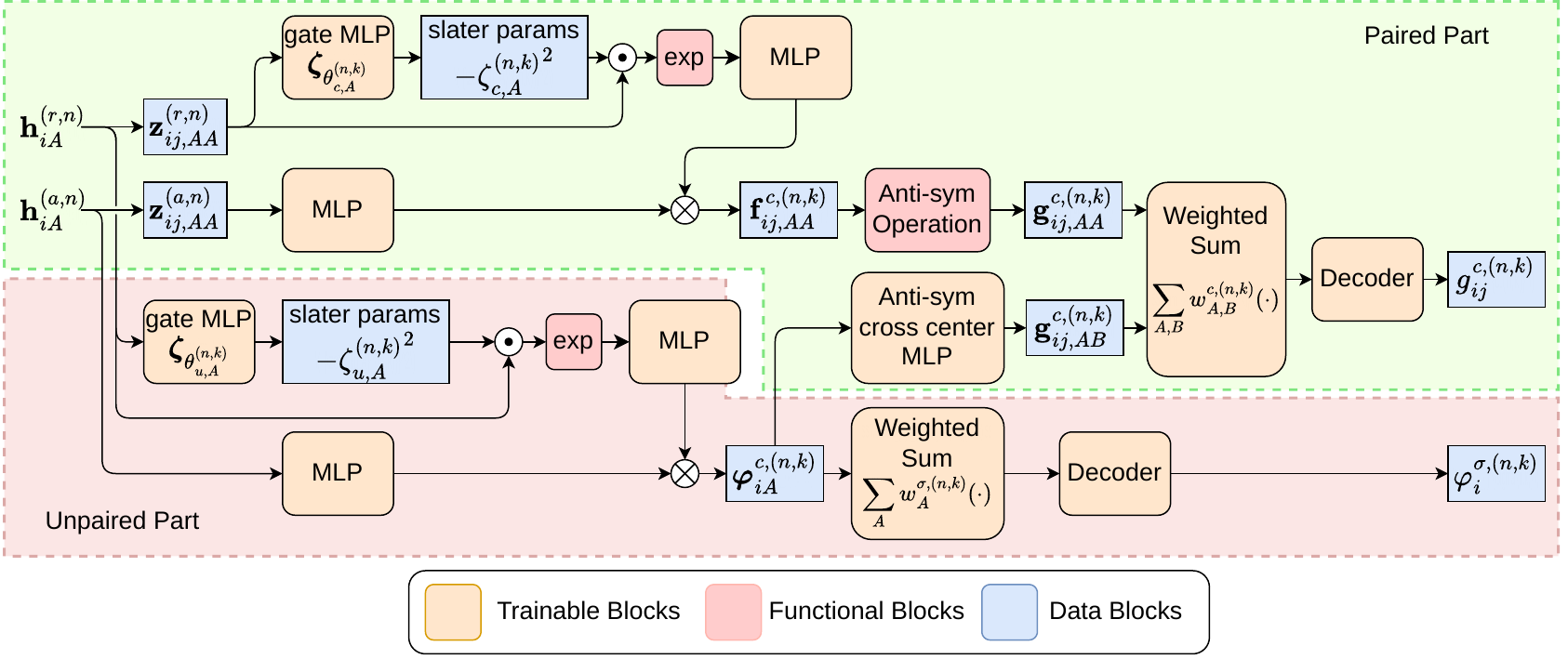}
    \caption{STO-inspired radial-angular parameterization of the electron-pairing functions in ArcPsi. }
    \label{fig:orb_func}
\end{figure}

The radial-angular factorization is illustrated in Fig.~\ref{fig:orb_func}.

By combining pairing within and across atomic centers, adaptive factorization of radial and angular components, and 
Pfaffian antisymmetrization, we obtain a compact representation that adapts to the local electronic environment. 
This representation allows the pair amplitudes and the resulting nodal structure of the antisymmetric component to 
be optimized jointly with the Jastrow and Backflow modules.

\subsection{Jastrow Correlation and Spatial Modulation}

To incorporate explicit electron correlations, we introduce a real-valued Jastrow factor combining an analytic Padé
component and a neural network correction:
\begin{equation}
    J_{\boldsymbol{\theta}}(\mathbf R) = J_{\text{Padé}}(\mathbf R) + J_{\mathrm{NN}}(\mathbf R).
\end{equation}

The analytic component accounts for short-range electron-electron and electron-nucleus correlations:
\begin{equation}
    J_{\text{Padé}}
    =
    \sum_{i<j}^{N_e}u_{\sigma_i\sigma_j}(r_{ij})
    +
    \sum_{i=1}^{N_e}\sum_{A=1}^{N_a}
    \chi_{A,\sigma_i}(r_{iA}),
\end{equation}
where the radial functions are parameterized as
\begin{align}
    u_{\sigma\sigma'}(r) &= \frac{a_1r+a_2r^2+\cdots}{1+b_1r+b_2r^2+\cdots},\\
    \chi_{A,\sigma}(r) &= \frac{c_1r+c_2r^2+\cdots}{1+d_1r+d_2r^2+\cdots}.
\end{align}
The linear coefficients are constrained by the Kato cusp conditions~\cite{kato1957eigenfunctions}: $a_1=1/2$ for opposite-spin pairs, $a_1=1/4$ for same-spin pairs, and $c_1=-Z_A$ for electron-nucleus pairs. The remaining coefficients are variational parameters.

The neural network correlation employs three independent channels for electron-nucleus, same-spin electron-electron, 
and opposite-spin electron-electron correlations. Pairwise distances are first expanded using Gaussian radial basis 
functions:
\begin{equation}
    \mathbf f_{\mathrm{G}}(r) = \left[ e^{-\zeta_1r^2}, e^{-\zeta_2r^2}, \ldots, e^{-\zeta_Kr^2} \right].
\end{equation}
Each channel adopts a Deep Sets architecture~\cite{zaheer2017deep} with shared pairwise embeddings and permutation-invariant sum aggregation:
\begin{equation}
    J_c(\mathbf R) = \rho_c\left( 
        \sum_{(p,q)\in\mathcal P_c} \phi_c\left[\mathbf f_{\mathrm{G}}(r_{pq})\right]
    \right),
\end{equation}
where $\phi_c$ and $\rho_c$ are channel-specific multilayer perceptrons. The pair sets $\mathcal P_c$ correspond 
to electron-nucleus, same-spin electron-electron, and opposite-spin electron-electron pairs, respectively. The total 
neural correction is
\begin{equation}
    J_{\mathrm{NN}} = J_{\mathrm{en}} + J_{\mathrm{ee},\parallel} + J_{\mathrm{ee},\perp}.
\end{equation}
This nonlinear aggregation captures collective dependencies among pairwise distances, providing an implicit representation 
of higher-order correlations while preserving permutation invariance. The analytic component enforces the short-range 
cusp conditions, while the neural correlation captures additional smooth correlation effects.

To further control the spatial decay and global amplitude of the wavefunction, we introduce a multicenter Gaussian envelope and a spin-resolved amplitude modulation function. The envelope is defined as
\begin{equation}
    \mathcal E(\mathbf R) = \prod_{i=1}^{N_e} \left[ \sum_{A=1}^{N_a} \exp(-\gamma_A r_{iA}^2) \right],
\end{equation}
where $\gamma_A$ are non-negative learnable parameters. Summing over nuclear centers provides a flexible spatial localization 
without requiring predefined electron-nucleus assignments.

The global amplitude modulation employs a spin-resolved Deep Sets architecture operating on the electron coordinates. For each spin channel $s \in \{\alpha,\beta\}$, the aggregated representation is
\begin{equation}
    \mathbf a_s = \frac{1}{N_s} \sum_{i\in\mathcal I_s} \left[ \phi_s(\mathbf r_i) + P_s(\mathbf r_i) \right],
\end{equation}
where $\phi_s$ is a multilayer perceptron and $P_s$ is a linear residual mapping. The two spin representations are 
concatenated as $\mathbf a = [\mathbf a_\alpha, \mathbf a_\beta]$, and mapped to a positive global amplitude correlation:
\begin{equation}
    \mathcal A_{\boldsymbol{\theta}}(\mathbf R) = \exp \left[ \rho(\mathbf a)+P_\rho(\mathbf a) \right],
\end{equation}
where $\rho$ and $P_\rho$ denote a multilayer perceptron and a linear projection, respectively.

Both the envelope and amplitude modulation are positive scalar functions. Together with the real-valued Jastrow factor, 
they modify the wavefunction amplitude without altering its nodal structure.


\section{Variational Monte Carlo and Optimization}

We optimize the variational parameters of ArcPsi using variational Monte Carlo (VMC). The optimization involves
Monte Carlo sampling, statistical estimation of the variational energy and its gradient, and parameter updates
using stochastic reconfiguration (SR). To accommodate the heterogeneous parameterization of ArcPsi, we introduce 
a blockwise SR approximation and a dual-space formulation to reduce inter-block metric coupling and the computational 
cost of solving high-dimensional linear systems. Hartree--Fock pretraining and staged optimization are further 
used to improve initialization and optimization stability.


\subsection{Variational Objective and Monte Carlo Sampling}

For a parameterized many-electron wavefunction $\Psi_{\boldsymbol{\theta}}(\mathbf R)$, where $\boldsymbol{\theta}$ denotes all trainable parameters and $\mathbf R=(\mathbf r_1,\ldots,\mathbf r_{N_e})$ represents the coordinates of $N_e$ electrons, the VMC objective is to minimize the variational energy:
\begin{equation}
    E(\boldsymbol{\theta}) =
    \frac{
        \langle\Psi_{\boldsymbol{\theta}}|\hat H|\Psi_{\boldsymbol{\theta}}\rangle
    }{
        \langle\Psi_{\boldsymbol{\theta}}|\Psi_{\boldsymbol{\theta}}\rangle
    },
\label{eq:variational_energy}
\end{equation}
where $\hat H$ is the non-relativistic electronic Hamiltonian. The probability distribution and local energy are defined as
\begin{align}
    p_{\boldsymbol{\theta}}(\mathbf R) &= \frac{
        |\Psi_{\boldsymbol{\theta}}(\mathbf R)|^2
    }{
        \int d\mathbf R\,|\Psi_{\boldsymbol{\theta}}(\mathbf R)|^2
    }, \\
    E_L(\mathbf R) &= \frac{
        \hat H\Psi_{\boldsymbol{\theta}}(\mathbf R)
    }{
        \Psi_{\boldsymbol{\theta}}(\mathbf R)
    }.
\end{align}
Here and hereafter, the dependence of $E_L$ on $\boldsymbol{\theta}$ is omitted for brevity. For the real-valued 
wavefunctions considered in this work, the energy gradient is given by
\begin{equation}
    \frac{\partial E}{\partial\theta_i} = 2\left\langle 
        \left( E_L-\langle E_L\rangle \right) O_i(\mathbf R)
    \right\rangle,
\end{equation}
where
\begin{equation}
    O_i(\mathbf R) = \frac{\partial\ln|\Psi_{\boldsymbol{\theta}}(\mathbf R)|} {\partial\theta_i}
\end{equation}
is the logarithmic derivative of the wavefunction with respect to the $i$-th parameter, and $\langle\cdot\rangle$ 
denotes an expectation over $p_{\boldsymbol{\theta}}$.

Electronic configurations are generated using the Metropolis-Hastings (MH) algorithm with symmetric proposals, targeting 
the probability distribution $p_{\boldsymbol{\theta}} (\mathbf R)$. Multiple walkers are evolved in parallel, with 
persistent Markov chains retaining their configurations between consecutive optimization steps to reduce repeated 
initialization and equilibration overhead. 

To reduce sampling costs, we reuse configurations sampled at one optimization step for several subsequent steps
through importance reweighting. Specifically, let $\{\mathbf R^{(n)}\}_{n=1}^{M}$ denote configurations
sampled at step $t$ from the reference distribution $q_{\mathrm{ref}}(\mathbf R)=p_{\boldsymbol{\theta}_t}(\mathbf R)$.
For a subsequent parameter set $\boldsymbol{\theta}_{t+i}$, the unnormalized and normalized importance weights are defined as
\begin{equation}
    \bar{w}_n = \frac{
        |\Psi_{\boldsymbol{\theta}_{t+i}}(\mathbf R^{(n)})|^2
    }{
        |\Psi_{\boldsymbol{\theta}_t}(\mathbf R^{(n)})|^2
    }, \qquad
    w_n = \frac{\bar w_n}{\sum_{m=1}^{M}\bar w_m}.
\end{equation}
Accordingly, the variational energy is estimated using self-normalized importance sampling:
\begin{equation}
    \hat E(\boldsymbol{\theta}_{t+i}) = \sum_{n=1}^{M} w_n E_L(\mathbf R^{(n)}).
\end{equation}

The effective sample size (ESS) is employed to monitor importance-weight degeneracy:
\begin{equation}
    N_{\mathrm{eff}} = \frac{1}{\sum_{n=1}^{M}w_n^2}, \qquad
    r_{\mathrm{ESS}} = \frac{N_{\mathrm{eff}}}{M}.
\end{equation}
Here, $r_\mathrm{ESS}$ approaches unity for approximately uniform weights and decreases as the reference and target 
distributions diverge. This weight-based ESS does not account for temporal autocorrelation between Markov chain samples. 
Reference configurations are periodically refreshed through continued MH sampling, with the sampling parameters provided 
in the Supporting Information. 


\subsection{Blockwise Dual-Space Stochastic Reconfiguration}

We employ stochastic reconfiguration (SR) to optimize the variational parameters. The SR metric tensor is defined 
by the covariance of the wavefunction logarithmic derivatives:
\begin{equation}
    S_{ij} = \langle O_iO_j\rangle - \langle O_i\rangle\langle O_j\rangle.
\end{equation}
The regularized SR equation is
\begin{equation}
    (S+\lambda I)\mathbf u=\mathbf g,
\end{equation}
where $\mathbf g = \nabla_{\boldsymbol{\theta}}E$, $\lambda$ is the damping coefficient, and $\mathbf{u}$ is the preconditioned
update direction.

\paragraph{Blockwise approximation.}

The neural network wavefunction consists of heterogeneous modules with different functional roles, parameter scales, 
and optimization responses. In full SR, the cross-covariance terms between modules couple their updates through a 
unified metric tensor. To enable independent preconditioning of different network channels, we partition the parameters
into $B$ non-overlapping blocks:
\begin{equation}
    \boldsymbol{\theta} = \left( \boldsymbol{\theta}^{(1)}, \ldots, \boldsymbol{\theta}^{(B)} \right),
\end{equation}
and approximate the full metric tensor by a block-diagonal matrix:
\begin{equation}
    S \approx S_{\mathrm{block}} = \operatorname{diag} \left(S^{(1)},\ldots,S^{(B)}\right).
\end{equation}
The SR equation is consequently decomposed into independent subproblems:
\begin{equation}
    \left( S^{(b)}+\lambda_b I_{P_b} \right) \mathbf{u}^{(b)} = \mathbf g^{(b)},
\label{eq:block_sr}
\end{equation}
where $P_b$ is the number of parameters in block $b$. This approximation preserves intra-block parameter correlations 
while neglecting inter-block metric coupling, allowing each block to employ independent damping and optimization 
settings. The different modules nevertheless remain coupled through the shared wavefunction and variational energy 
objective. 

\paragraph{Dual-space formulation.}

For a parameter block containing $P_b$ parameters, explicitly constructing its SR metric tensor requires $O(P_b^2)$ 
memory. To reduce the computational cost when $P_b$ exceeds the number of Monte Carlo samples $M$, we reformulate 
the SR equation in sample space.

Given $M$ configurations $\{\mathbf R_n\}_{n=1}^{M}$, we define the weighted and centered logarithmic derivative matrix 
for block $b$ as
\begin{equation}
    X^{(b)}_{ni} = \sqrt{w_n} \left[ O^{(b)}_{ni} - \sum_{m=1}^{M} w_m O^{(b)}_{mi} \right],
\end{equation}
where
\begin{equation}
    O^{(b)}_{ni} = \frac{\partial\ln|\Psi_{\boldsymbol{\theta}}(\mathbf R_n)|}{\partial\theta_i^{(b)}}.
\end{equation}
The corresponding metric tensor and energy gradient can be expressed as follows:
\begin{align}
    S^{(b)} &= (X^{(b)})^{\mathrm T}X^{(b)},\\
    \mathbf g^{(b)} &= (X^{(b)})^{\mathrm T}\mathbf f,
\end{align}
where the sample-space vector $\mathbf{f}$ is defined by
\begin{equation}
    f_n = 2\sqrt{w_n} \left[ E_L(\mathbf R_n)-\langle E_L\rangle \right],
    \qquad
    \langle E_L\rangle = \sum_{n=1}^{M}w_n E_L(\mathbf R_n).
\end{equation}
Substituting these expressions into Eq.~\eqref{eq:block_sr} yields
\begin{equation}
    \left[(X^{(b)})^{\mathrm T}X^{(b)}+\lambda_b I_{P_b}\right]\mathbf u^{(b)} = (X^{(b)})^{\mathrm T}\mathbf f.
\end{equation}
Using the identity
\begin{equation}
    (X^{\mathrm T}X+\lambda I)^{-1}X^{\mathrm T} = X^{\mathrm T}(XX^{\mathrm T}+\lambda I)^{-1},
\end{equation}
we obtain the dual-space SR update:
\begin{equation}
    \mathbf{u}^{(b)} = (X^{(b)})^{\mathrm T} \left[
        X^{(b)}(X^{(b)})^{\mathrm T} +\lambda_b I_M
    \right]^{-1}\mathbf f.
\label{eq:dual_sr}
\end{equation}

This transformation reduces the dimension of the linear system from $P_b \times P_b$ to $M \times M$, offering computational 
advantages when $P_b \gg M$. Thus, the blockwise approximation enables independent preconditioning of heterogeneous 
network modules, while the dual-space formulation reduces the computational cost associated with high-dimensional 
SR systems.

\paragraph{Numerical stabilization and updates.}
 
To improve numerical stability, we apply local-energy clipping based on the median and mean absolute deviation
from the median. The clipped local energies are used to construct the sample-space vector $\mathbf f$, while the
logarithmic derivative matrix $X^{(b)}$ is computed from the wavefunction derivatives. This results in a modified
estimate of the SR update.

Each parameter block employs an independent damping coefficient $\lambda_b$. We apply an exponential moving average to the blockwise SR update directions:
\begin{align}
    \mathbf m^{(b)}_t &= \beta\mathbf m^{(b)}_{t-1} + (1-\beta)\mathbf u^{(b)}_t,\\
    \boldsymbol{\theta}^{(b)}_{t+1} &= \boldsymbol{\theta}^{(b)}_t - \eta_b\mathbf m^{(b)}_t,
\end{align}
where $\eta_b$ is the block-specific learning rate and $\beta$ is the momentum coefficient.


\subsection{Pretraining and Staged Optimization}
To obtain a suitable initialization for VMC optimization, we first perform supervised pretraining against Hartree--Fock 
(HF) reference wavefunctions obtained using Gaussian 16 \cite{frisch2016gaussian16}. The pretrained network is fitted to the reference HF wavefunction using the Levenberg--Marquardt (LM) method.

The pretrained wavefunction is defined as 
\begin{equation}
    \Psi_{\boldsymbol{\theta}}^{\mathrm{pre}}(\mathbf R) =
    \Psi_{\mathrm{sym}}(\mathbf R) \times
    \Psi_{\mathrm{anti}}^{(1)}(\mathbf R).
\end{equation}

Depending on the numerical characteristics of the reference wavefunction, either mean squared error (MSE) or relative 
mean squared error (Relative MSE) is employed:
\begin{align}
    \mathcal L_{\mathrm{MSE}} &=
    \frac{1}{M}\sum_{n=1}^{M} \left[ 
        \Psi_{\boldsymbol{\theta}}^{\mathrm{pre}}(\mathbf R_n) - \Psi_{\mathrm{HF}}(\mathbf R_n)
    \right]^2,\\
    \mathcal L_{\mathrm{RelMSE}} &=
    \frac{1}{M}\sum_{n=1}^{M} \frac{\left[
            \Psi_{\boldsymbol{\theta}}^{\mathrm{pre}}(\mathbf R_n) - \Psi_{\mathrm{HF}}(\mathbf R_n)
        \right]^2
    }{
        \Psi_{\mathrm{HF}}^2(\mathbf R_n)+\tau^2
    },
\end{align}
where $\tau$ is a numerical stabilization parameter. The relative MSE assigns greater relative importance to regions 
with small reference wavefunction amplitudes. The parameters yielding the lowest validation loss are retained for 
subsequent VMC optimization.

During VMC optimization, the learning rate is linearly decayed to a prescribed final value, while the block-specific 
SR damping coefficients are adjusted using a condition-triggered schedule based on local-energy fluctuations. When the 
local-energy standard deviation remains below a predefined threshold for several consecutive iterations, the damping 
coefficients of selected parameter blocks are updated, while the pretrained-channel blocks are generally excluded 
from this adjustment.

The training batch size, local energy clipping range, and the Monte Carlo sampling interval are further adjusted 
according to the local energy fluctuations and the current energy range. These strategies balance the computational 
cost and numerical stability across different optimization stages. Detailed hyperparameters, scheduling criteria, 
and implementation settings are provided in the Supporting Information.


\section{Results}


\subsection{Ground-State Energy Benchmarks}

To evaluate the variational flexibility of ArcPsi across different electron numbers, 
spin multiplicities, and nuclear geometries, we consider a set of neutral atoms and small molecules. The atomic systems 
include Li, Be, B, C, N, O, and F, covering different electronic configurations and open shell structures. The molecular 
systems include H$_3$, LiH, Li$_2$, HF, H$_2$O, NH$_3$, and CH$_4$, covering both two-center and multicenter systems.

All calculations employ the nonrelativistic Hamiltonian within the BO approximation, with energies reported in Hartree 
($E_h$). The final variational energies are evaluated using independent Monte Carlo sampling after optimization.

The correlation-energy recovery ratio is used to quantify the accuracy of the wavefunction in describing electronic 
correlation:
\begin{equation}
    \eta_{\mathrm{corr}} =
    \frac{E_{\mathrm{HF}}^{\mathrm{CBS}}-E_{\mathrm{VMC}}}
         {E_{\mathrm{HF}}^{\mathrm{CBS}}-E_{\mathrm{ref}}}
    \times 100\%.
    \label{eq:accuracy_corr_recovery}
\end{equation}
Here, $E_{\mathrm{HF}}^{\mathrm{CBS}}$ denotes the Hartree--Fock energy at the complete basis set (CBS) limit, and 
$E_{\mathrm{ref}}$ denotes the corresponding reference energy.

\begin{table}[htbp]
    \centering
    \caption{Ground-state total energies and correlation-energy recovery ratios for neutral atoms.}
    \label{tab:atom_accuracy}
    \small
    \setlength{\tabcolsep}{5pt}
    \begin{tabular}{
        l
        S[table-format=-3.6]
        S[table-format=-3.8]
        S[table-format=-3.8(2)]
        S[table-format=3.2]
    }
        \toprule
        {Atom}
        & {$E_{\mathrm{HF}}^{\mathrm{CBS}}$ ($E_h$)}
        & {$E_{\mathrm{ref}}$ ($E_h$)}
        & {$E_{\mathrm{VMC}}$ ($E_h$)}
        & {$\eta_{\mathrm{corr}}$ (\%)}
        \\
        \midrule
        Li & -7.432747 & -7.47806032 & -7.478012(11)  & 99.9 \\
        Be & -14.57301 & -14.66736   & -14.667270(43) & 99.9 \\
        B  & -24.53316 & -24.65391   & -24.653070(69) & 99.3 \\
        C  & -37.6938  & -37.8450    & -37.84397(10)  & 99.3 \\
        N  & -54.4047  & -54.5892    & -54.58840(23)  & 99.6 \\
        O  & -74.8192  & -75.0673    & -75.06518(27)  & 99.2 \\
        F  & -99.4168  & -99.7339    & -99.73123(27)  & 99.2 \\
        \bottomrule
    \end{tabular}
    \vspace{3pt}

    \parbox{\linewidth}{\footnotesize
    $E_{\mathrm{HF}}^{\mathrm{CBS}}$ and $E_{\mathrm{ref}}$ are taken from Refs.~\cite{pfau2020ferminet} and 
    \cite{chakravorty1993}, respectively.
    Parenthetical values denote the standard errors estimated from independent Monte Carlo evaluations.}
\end{table}

Tables~\ref{tab:atom_accuracy} and \ref{tab:molecule_accuracy} summarize the ground-state total energies and correlation 
energy recovery ratios for the atomic and molecular systems, respectively. The corresponding geometries and spin configurations 
are provided in the Supplementary Information.

ArcPsi achieves correlation-energy recovery ratios of 99.2\%--99.9\% for the atomic systems 
and 99.0\%--99.9\% for the molecular systems with available reference data. These results demonstrate its 
applicability to systems with different electronic configurations and molecular structures involving multiple 
nuclear centers.

\begin{table}[tbp]
    \centering
    \caption{Ground-state total energies and correlation-energy recovery ratios for small molecules.}
    \label{tab:molecule_accuracy}
    \small
    \setlength{\tabcolsep}{3pt}
    \begin{tabular}{
        l
        l
        S[table-format=-3.6]
        S[table-format=-3.6(2)]
        S[table-format=-3.6(2)]
        S[table-format=2.1]
    }
        \toprule
        {Molecule}
        & {Geometry}
        & {$E_{\mathrm{HF}}^{\mathrm{CBS}}$ ($E_h$)}
        & {$E_{\mathrm{ref}}$ ($E_h$)}
        & {$E_{\mathrm{VMC}}$ ($E_h$)}
        & {$\eta_{\mathrm{corr}}$ (\%)}
        \\
        \midrule
        H$_3$ & $D_{3h},\,R=1.9711\,a_0$ &   & -1.57433   & -1.5753300(50)  &  \\
        LiH    & $R=3.015\,a_0$ &  -7.98737  & -8.070548  & -8.070440(14)   & 99.9 \\
        Li$_2$ & $R=5.051\,a_0$ & -14.87155  & -14.995400 & -14.994370(64)  & 99.2 \\
        HF     & $R=1.733\,a_0$ & -100.0714  & -100.458   & -100.45546(29)  & 99.4 \\
        H$_2$O & Equilibrium    & -76.067488 & -76.43894  & -76.43544(32)   & 99.1 \\
        NH$_3$ & Equilibrium    & -56.2247   & -56.5644   & -56.56173(14)   & 99.2 \\
        CH$_4$ & Equilibrium    & -40.2171   & -40.5150   & -40.512221(90)  & 99.1 \\
        \bottomrule
    \end{tabular}
    \vspace{3pt}

    \parbox{\linewidth}{\footnotesize
    The reference energies for LiH and Li$_2$ are taken from Refs.~\cite{cencek2000,filippi1996}, and their 
    Hartree--Fock/CBS energies and equilibrium bond lengths from Ref.~\cite{pfau2020ferminet}.
    The Hartree--Fock limit and reference energy for HF are taken from Refs.~\cite{peterson1993,luchow1996}, 
    respectively.
    The corresponding values for H$_2$O are taken from Refs.~\cite{shahbazian2005,caffarel2016}.
    The Hartree--Fock/CBS and CCSD(T)/CBS energies and G3 geometries for NH$_3$ and CH$_4$ are taken from 
    Ref.~\cite{pfau2020ferminet}.
    H$_3$ is evaluated at the $D_{3h}$ minimum energy conical intersection geometry, with its geometry and 
    approximate reference energy taken from the BKMP2 potential energy surface \cite{boothroyd1996}. Its 
    correlation-energy recovery ratio is not reported because of the finite accuracy of this reference and 
    the absence of a corresponding Hartree--Fock/CBS value.
    Cartesian coordinates of the other molecular systems are provided in the Supplementary Information.
    Parenthetical values indicate Monte Carlo statistical uncertainties in the last reported digits.}
\end{table}

\subsection{ArcPsi Model Size and Optimization Steps}

We report the total number of trainable parameters and optimization steps for each system. The parameter count 
includes the Jastrow, Pfaffian, and Backflow components, together with the associated feature mapping and 
decoding modules. Shared parameters are counted only once. Each variational optimization step typically uses 
32768 Monte Carlo samples, which are processed in batches of 4096 or 8192 samples to reduce memory consumption. 
Table~\ref{tab:model_complexity} summarizes the model sizes and optimization steps.

\begin{table}[htbp]
    \centering
    \caption{ArcPsi parameter counts and optimization steps for atomic and molecular systems.}
    \label{tab:model_complexity}
    \small
    \setlength{\tabcolsep}{5pt}
    \begin{tabular}{
        l
        c
        r
        c
        c
    }
        \toprule
        {System}
        & {$N_e$}
        & {$P_{\mathrm{total}}$}
        & {$N_{\mathrm{pre}}$}
        & {$N_{\mathrm{step}}$}
        \\
        \midrule
        Li   &  3 &  76828 & 200 & 5000 \\
        Be   &  4 & 180946 & 200 & 1000 \\
        B    &  5 & 206048 & 200 & 1000 \\
        C    &  6 & 144848 & 200 & 1000 \\
        N    &  7 & 272130 & 300 &  800 \\
        O    &  8 & 281649 & 300 & 1000 \\
        F    &  9 & 404505 & 300 & 3000 \\
        \midrule
        H3     &  3 & 206983 & 200 & 300 \\
        LiH    &  4 & 253824 & 300 & 1000 \\
        Li$_2$ &  6 & 242026 & 200 & 2000 \\
        HF     & 10 & 241504 & 200 & 1000 \\
        H$_2$O & 10 & 274184 & 100 & 3000 \\
        NH$_3$ & 10 & 269850 & 100 & 1500 \\
        CH$_4$ & 10 & 259380 & 100 & 2000 \\
        \bottomrule
    \end{tabular}

    \vspace{3pt}
    \parbox{\linewidth}{\footnotesize
    $N_e$ denotes the total number of electrons;
    $P_{\mathrm{total}}$ denotes the total number of trainable parameters;
    $N_{\mathrm{pre}}$ and $N_{\mathrm{step}}$ denote the number of pretraining and variational optimization 
    steps, respectively.}
\end{table}

The parameter counts are generally on the order of $10^5$, with most reported models containing fewer than 
$3\times10^5$ parameters. Across the molecular systems, the parameter counts range from approximately $2.1\times10^5$ 
to $2.8\times10^5$, despite differences in electron number and nuclear configuration. The optimization consists 
of 100--300 pretraining steps followed by 300--5000 variational optimization steps, with most systems reaching 
the reported accuracy within 3000 steps.

We further compare the model size with representative neural network wavefunctions. FermiNet contains approximately 
$7\times10^5$ parameters in a typical configuration \cite{pfau2020ferminet,spencer2020,gerard2022}. PauliNet uses approximately 
$10^5$ neural network parameters together with multideterminant reference wavefunctions and physical constraints 
\cite{hermann2020paulinet,gerard2022}. Psiformer uses approximately $1.6\times10^6$ and $6.4\times10^6$ parameters in its 
Small and Large configurations, respectively \cite{vonglehn2023psiformer}. A comparison for common molecular systems is 
presented in Table~\ref{tab:parameter_comparison}.

\begin{table}[tbp]
    \centering
    \caption{Comparison of parameter counts for ArcPsi and existing neural wavefunctions.}
    \label{tab:parameter_comparison}
    \small
    \setlength{\tabcolsep}{4pt}
    \begin{tabular}{
        l
        r
        r
        r
        r
        r
    }
        \toprule
        {System}
        & {ArcPsi}
        & {FermiNet-S}
        & {FermiNet-L}
        & {Psiformer-S}
        & {Psiformer-L}
        \\
        \midrule
        LiH    & 253824 & 683744 & 2610400 & 1593858 & 6366210 \\
        Li$_2$ & 242026 & 700384 & 2676448 & 1602178 & 6399234 \\
        NH$_3$ & 269850 & 741088 & 2823392 & 1621506 & 6470658 \\
        CH$_4$ & 259380 & 744800 & 2830816 & 1622850 & 6473346 \\
        \bottomrule
    \end{tabular}

    \vspace{3pt}
    \parbox{\linewidth}{\footnotesize
    FermiNet-S and FermiNet-L denote the Small and Large configurations of FermiNet, respectively. 
    Psiformer-S and Psiformer-L denote the corresponding configurations of Psiformer. Parameter counts are 
    taken from published configurations reported in Refs.~\cite{pfau2020ferminet,spencer2020,gerard2022,vonglehn2023psiformer}.}
\end{table}

Across the four shared molecular benchmarks, ArcPsi uses approximately 34.6\%--37.1\% of the parameters of 
FermiNet-S and 15.1\%--16.6\% of those of Psiformer-S, while achieving correlation-energy recovery ratios 
above 99\%.

\section{Discussion}

The numerical results demonstrate that ArcPsi can achieve high variational accuracy for atoms and
small molecules with relatively compact parameterizations. These results support the feasibility of
combining explicit physical structures with structured radial and angular representations in neural
Pfaffian wavefunctions. However, the benchmarks establish the performance of the complete architecture
rather than the individual contributions of its components.

Model size is particularly relevant to VMC because local-energy calculations require second derivatives
with respect to electron coordinates, while parameter optimization requires derivatives with respect to
model parameters. The dual-space formulation avoids constructing the full parameter-space SR matrix,
and the blockwise approximation allows independent preconditioning of channels with different
initializations, amplitude scales, and parameter sensitivities. This approximation neglects metric
coupling between parameter blocks but provides greater flexibility in their optimization.
Although the parameter counts of ArcPsi are smaller than those of representative FermiNet and
Psiformer configurations on shared benchmarks, parameter count alone does not determine computational
cost. The cost of evaluating the wavefunction and its derivatives, as well as the sampling and
optimization procedures, must also be considered. Systematic studies of individual architectural
components and computational performance remain subjects for future investigation.

The present study primarily addresses ground-state electronic-structure calculations for atoms and
small molecules at fixed nuclear configurations, with independent variational optimization for each
system. The applicability of ArcPsi to larger molecules and strongly correlated systems, including
chemical bond dissociation, remains to be established more systematically. Inter-geometry parameter
sharing and wavefunction transfer, as explored in related work \cite{scherbela2022weightsharing},
also offer promising directions for extending ArcPsi to continuous nuclear configurations and
the construction of potential energy surfaces.

\section{Conclusion}

We introduce ArcPsi, a Pfaffian-based neural wavefunction architecture designed to balance wavefunction expressivity and model complexity through explicit physical structures and learnable feature representations. Its Jastrow factor describes electron correlation and imposes short-range physical constraints, while STO-inspired radial-angular pairing functions, radial and angular Backflow features, and multicenter aggregation capture environment-dependent many-body correlations. A blockwise Dual-SR optimization strategy with independent damping parameters is used to improve the flexibility of variational optimization.

We evaluate ArcPsi on second-period atoms and several diatomic and polyatomic molecules. For systems with available high-accuracy reference data, ArcPsi recovers approximately 99\% or more of the correlation energy. Most ArcPsi models contain fewer than $3\times10^5$ trainable parameters, while the fluorine model contains approximately $4.0\times10^5$ parameters. The reported variational optimizations require 300--5000 steps. Compared with representative FermiNet and Psiformer configurations reported in the literature, ArcPsi uses fewer parameters on shared molecular benchmarks. These results show that physical priors and structured electron-correlation representations can support accurate variational electronic-structure calculations with relatively compact models.

Future work will investigate the applicability of ArcPsi to larger molecules and strongly correlated 
systems. The joint optimization of multiple nuclear configurations and the construction of continuous potential 
energy surfaces also provide promising directions for further development.

\bibliographystyle{unsrt} 
\bibliography{references_main}

@article{foulkes2001qmc,
  author = {Foulkes, W. M. C. and Mitas, Lubos and Needs, R. J. and Rajagopal, G.},
  title = {Quantum Monte Carlo simulations of solids},
  journal = {Reviews of Modern Physics},
  volume = {73},
  pages = {33--83},
  year = {2001},
  doi = {10.1103/RevModPhys.73.33}
}

@article{hermann2023review,
  author = {Hermann, Jan and Spencer, James and Choo, Kenny and Mezzacapo, Antonio and Foulkes, W. M. C. and Pfau, David and Carleo, Giuseppe and No{\'e}, Frank},
  title = {Ab initio quantum chemistry with neural-network wavefunctions},
  journal = {Nature Reviews Chemistry},
  volume = {7},
  pages = {692--709},
  year = {2023},
  doi = {10.1038/s41570-023-00516-8},
  url = {https://www.nature.com/articles/s41570-023-00516-8}
}

@article{bajdich2006pfaffian,
  author = {Bajdich, M. and Mitas, L. and Drobny, G. and Wagner, L. K. and Schmidt, K. E.},
  title = {Pfaffian Pairing Wave Functions in Electronic-Structure Quantum Monte Carlo Simulations},
  journal = {Physical Review Letters},
  volume = {96},
  pages = {130201},
  year = {2006},
  doi = {10.1103/PhysRevLett.96.130201}
}

@article{bajdich2008pfaffian,
  author = {Bajdich, M. and Mitas, L. and Wagner, L. K. and Schmidt, K. E.},
  title = {Pfaffian pairing and backflow wavefunctions for electronic structure quantum Monte Carlo methods},
  journal = {Physical Review B},
  volume = {77},
  pages = {115112},
  year = {2008},
  doi = {10.1103/PhysRevB.77.115112}
}

@article{hermann2020paulinet,
  author = {Hermann, Jan and Sch\"atzle, Zeno and No\'e, Frank},
  title = {Deep-neural-network solution of the electronic Schr\"odinger equation},
  journal = {Nature Chemistry},
  volume = {12},
  pages = {891--897},
  year = {2020},
  doi = {10.1038/s41557-020-0544-y}
}

@article{pfau2020ferminet,
  author = {Pfau, David and Spencer, James S. and Matthews, Alexander G. D. G. and Foulkes, W. M. C.},
  title = {Ab initio solution of the many-electron Schr\"odinger equation with deep neural networks},
  journal = {Physical Review Research},
  volume = {2},
  pages = {033429},
  year = {2020},
  doi = {10.1103/PhysRevResearch.2.033429}
}

@inproceedings{vonglehn2023psiformer,
  author = {von Glehn, Ingrid and Spencer, James S. and Pfau, David},
  title = {A Self-Attention Ansatz for Ab-initio Quantum Chemistry},
  booktitle = {International Conference on Learning Representations},
  year = {2023},
  url = {https://openreview.net/forum?id=xveTeHVlF7j}
}

@article{schatzle2023deepqmc,
  author = {Sch\"atzle, Z. and Szab\'o, P. B. and Mezera, M. and Hermann, J. and No\'e, F.},
  title = {{DeepQMC}: An open-source software suite for variational optimization of deep-learning molecular wave functions},
  journal = {The Journal of Chemical Physics},
  volume = {159},
  pages = {094108},
  year = {2023},
  doi = {10.1063/5.0157512}
}

@inproceedings{gao2024neuralpfaffians,
  author = {Gao, Nicholas and G\"unnemann, Stephan},
  title = {Neural Pfaffians: Solving Many Many-Electron Schr\"odinger Equations},
  booktitle = {Advances in Neural Information Processing Systems},
  volume = {37},
  year = {2024},
  url = {https://proceedings.neurips.cc/paper_files/paper/2024/hash/e2d28c3ec49945e1922943070ffd21e8-Abstract-Conference.html}
}

@article{kim2024fermigases,
  author  = {Kim, Jane and Pescia, Gabriel and Fore, Bryce and Nys, Jannes
             and Carleo, Giuseppe and Gandolfi, Stefano
             and Hjorth-Jensen, Morten and Lovato, Alessandro},
  title   = {Neural-network quantum states for ultra-cold Fermi gases},
  journal = {Communications Physics},
  volume  = {7},
  pages   = {148},
  year    = {2024},
  doi     = {10.1038/s42005-024-01613-w}
}

@article{lopezrios2006,
  title={Inhomogeneous backflow transformations
         in quantum Monte Carlo calculations},
  author={L{\'o}pez R{\'i}os, P. and
          Ma, A. and
          Drummond, N. D. and
          Towler, M. D. and
          Needs, R. J.},
  journal={Physical Review E},
  volume={74},
  pages={066701},
  year={2006},
  doi={10.1103/PhysRevE.74.066701}
}

@inproceedings{gilmer2017mpnn,
  author = {Gilmer, Justin and Schoenholz, Samuel S. and Riley, Patrick F. and Vinyals, Oriol and Dahl, George E.},
  title = {Neural Message Passing for Quantum Chemistry},
  booktitle = {Proceedings of the 34th International Conference on Machine Learning},
  series = {Proceedings of Machine Learning Research},
  volume = {70},
  pages = {1263--1272},
  year = {2017},
  url = {https://proceedings.mlr.press/v70/gilmer17a.html}
}

@inproceedings{schutt2017schnet,
  author = {Sch{\"u}tt, Kristof T. and Kindermans, Pieter-Jan and Sauceda, Huziel E. and Chmiela, Stefan and Tkatchenko, Alexandre and M{\"u}ller, Klaus-Robert},
  title = {{SchNet}: A continuous-filter convolutional neural network for modeling quantum interactions},
  booktitle = {Advances in Neural Information Processing Systems},
  volume = {30},
  year = {2017},
  url = {https://arxiv.org/abs/1706.08566}
}

@inproceedings{gasteiger2020dimenet,
  author = {Gasteiger, Johannes and Gro{\ss}, Janek and G{\"u}nnemann, Stephan},
  title = {Directional Message Passing for Molecular Graphs},
  booktitle = {International Conference on Learning Representations},
  year = {2020},
  url = {https://arxiv.org/abs/2003.03123}
}

@article{slater1930atomic,
  author  = {Slater, John C.},
  title   = {Atomic Shielding Constants},
  journal = {Physical Review},
  volume  = {36},
  number  = {1},
  pages   = {57--64},
  year    = {1930},
  doi     = {10.1103/PhysRev.36.57}
}

@article{chen2024minsr,
  author  = {Chen, Ao and Heyl, Markus},
  title   = {Empowering deep neural quantum states through efficient optimization},
  journal = {Nature Physics},
  volume  = {20},
  pages   = {1476--1481},
  year    = {2024},
  doi     = {10.1038/s41567-024-02566-1}
}

@article{kato1957eigenfunctions,
  author  = {Kato, Tosio},
  title   = {On the eigenfunctions of many-particle systems in quantum mechanics},
  journal = {Communications on Pure and Applied Mathematics},
  volume  = {10},
  number  = {2},
  pages   = {151--177},
  year    = {1957},
  doi     = {10.1002/cpa.3160100201}
}

@inproceedings{zaheer2017deep,
  title={Deep Sets},
  author={Zaheer, Manzil and Kottur, Satwik
    and Ravanbakhsh, Siamak and Poczos, Barnabas
    and Salakhutdinov, Ruslan and Smola, Alexander},
  booktitle={Advances in Neural Information
    Processing Systems},
  volume={30},
  year={2017}
}

@misc{frisch2016gaussian16,
    author = {Frisch, M. J. and Trucks, G. W. and Schlegel, H. B. and
              Scuseria, G. E. and Robb, M. A. and Cheeseman, J. R. and
              Scalmani, G. and Barone, V. and Petersson, G. A. and
              Nakatsuji, H. and Li, X. and Caricato, M. and
              Marenich, A. V. and Bloino, J. and Janesko, B. G. and
              Gomperts, R. and Mennucci, B. and Hratchian, H. P. and
              Ortiz, J. V. and Izmaylov, A. F. and Sonnenberg, J. L. and
              Williams-Young, D. and Ding, F. and Lipparini, F. and
              Egidi, F. and Goings, J. and Peng, B. and Petrone, A. and
              Henderson, T. and Ranasinghe, D. and Zakrzewski, V. G. and
              Gao, J. and Rega, N. and Zheng, G. and Liang, W. and
              Hada, M. and Ehara, M. and Toyota, K. and Fukuda, R. and
              Hasegawa, J. and Ishida, M. and Nakajima, T. and
              Honda, Y. and Kitao, O. and Nakai, H. and Vreven, T. and
              Throssell, K. and Montgomery, J. A. and Peralta, J. E. and
              Ogliaro, F. and Bearpark, M. J. and Heyd, J. J. and
              Brothers, E. N. and Kudin, K. N. and Staroverov, V. N. and
              Keith, T. A. and Kobayashi, R. and Normand, J. and
              Raghavachari, K. and Rendell, A. P. and Burant, J. C. and
              Iyengar, S. S. and Tomasi, J. and Cossi, M. and
              Millam, J. M. and Klene, M. and Adamo, C. and Cammi, R. and
              Ochterski, J. W. and Martin, R. L. and Morokuma, K. and
              Farkas, O. and Foresman, J. B. and Fox, D. J.},
    title = {Gaussian 16, Revision A.03},
    publisher = {Gaussian, Inc.},
    address = {Wallingford, CT},
    year = {2016}
}

@article{chakravorty1993,
  author  = {Chakravorty, Subhas J. and Gwaltney, Steven R. and
             Davidson, Ernest R. and Parpia, Farid A. and
             Froese Fischer, Charlotte},
  title   = {Ground-state correlation energies for atomic ions with 3 to 18 electrons},
  journal = {Physical Review A},
  volume  = {47},
  number  = {5},
  pages   = {3649--3670},
  year    = {1993},
  doi     = {10.1103/PhysRevA.47.3649}
}

@article{cencek2000,
  author  = {Cencek, Wojciech and Rychlewski, Jacek},
  title   = {Benchmark calculations for He2+ and LiH molecules using explicitly correlated Gaussian functions},
  journal = {Chemical Physics Letters},
  volume  = {320},
  number  = {5--6},
  pages   = {549--552},
  year    = {2000},
  doi     = {10.1016/S0009-2614(00)00303-1}
}

@article{filippi1996,
  author  = {Filippi, Claudia and Umrigar, C. J.},
  title   = {Multiconfiguration wave functions for quantum Monte Carlo calculations of first-row diatomic molecules},
  journal = {The Journal of Chemical Physics},
  volume  = {105},
  number  = {1},
  pages   = {213--226},
  year    = {1996},
  doi     = {10.1063/1.471865}
}

@article{peterson1993,
  author  = {Peterson, Kirk A. and Kendall, Rick A. and Dunning, Thom H.},
  title   = {Benchmark calculations with correlated molecular wave functions. II. Configuration-interaction calculations on first-row diatomic hydrides},
  journal = {The Journal of Chemical Physics},
  volume  = {99},
  number  = {3},
  pages   = {1930--1944},
  year    = {1993},
  doi     = {10.1063/1.465307}
}

@article{luchow1996,
  author  = {L{\"u}chow, Arne and Anderson, James B.},
  title   = {Accurate quantum Monte Carlo calculations for hydrogen fluoride and the fluorine atom},
  journal = {The Journal of Chemical Physics},
  volume  = {105},
  number  = {11},
  pages   = {4636--4640},
  year    = {1996},
  doi     = {10.1063/1.472306}
}

@article{shahbazian2005,
  author  = {Shahbazian, Shant and Zahedi, Mansour},
  title   = {Towards a complete basis set limit of Hartree--Fock method: correlation-consistent versus polarized-consistent basis sets},
  journal = {Theoretical Chemistry Accounts},
  volume  = {113},
  pages   = {152--160},
  year    = {2005},
  doi     = {10.1007/s00214-005-0619-2}
}

@article{caffarel2016,
  author  = {Caffarel, Michel and Applencourt, Thomas and
             Giner, Emmanuel and Scemama, Anthony},
  title   = {Communication: Toward an improved control of the fixed-node error in quantum Monte Carlo: The case of the water molecule},
  journal = {The Journal of Chemical Physics},
  volume  = {144},
  number  = {15},
  pages   = {151103},
  year    = {2016},
  doi     = {10.1063/1.4947093}
}

@article{boothroyd1996,
    author  = {Boothroyd, A. I. and Keogh, W. J. and Martin, P. G. and Peterson, M. R.},
    title   = {A refined H3 potential energy surface},
    journal = {The Journal of Chemical Physics},
    volume  = {104},
    number  = {18},
    pages   = {7139--7152},
    year    = {1996},
    doi     = {10.1063/1.471430}
}

@misc{spencer2020,
    title = {Better, Faster Fermionic Neural Networks},
    author = {Spencer, James S. and Pfau, David and
              Botev, Aleksandar and Foulkes, W. M. C.},
    year = {2020},
    eprint = {2011.07125},
    archivePrefix = {arXiv},
    primaryClass = {physics.comp-ph},
    url = {https://arxiv.org/abs/2011.07125}
}

@inproceedings{gerard2022,
    title = {Gold-standard solutions to the Schr{\"o}dinger
             equation using deep learning:
             How much physics do we need?},
    author = {Gerard, Leon and Scherbela, Michael and
              Marquetand, Philipp and Grohs, Philipp},
    booktitle = {Advances in Neural Information Processing Systems},
    volume = {35},
    pages = {10282--10294},
    year = {2022},
    url = {https://arxiv.org/abs/2205.09438}
}

@article{scherbela2022weightsharing,
  author = {Scherbela, Michael and Reisenhofer, Rafael and Gerard, Leon and Marquetand, Philipp and Grohs, Philipp},
  title = {Solving the electronic Schr\"odinger equation for multiple nuclear geometries with weight-sharing deep neural networks},
  journal = {Nature Computational Science},
  volume = {2},
  pages = {331--341},
  year = {2022},
  doi = {10.1038/s43588-022-00228-x}
}

\end{document}